\documentclass[11pt,a4paper]{article}
\usepackage[T1]{fontenc}
\usepackage[utf8]{inputenc}
\usepackage{lmodern}
\usepackage[margin=1in]{geometry}
\usepackage{amsmath,amssymb,amsthm,mathtools}
\usepackage{booktabs}
\usepackage{multirow}
\usepackage{array}
\usepackage{tabularx}
\usepackage{graphicx}
\usepackage{longtable}
\usepackage{enumitem}
\usepackage{microtype}
\usepackage{xcolor}
\usepackage{hyperref}
\usepackage[nameinlink,noabbrev]{cleveref}
\hypersetup{
  colorlinks=true,
  linkcolor=blue!55!black,
  citecolor=blue!55!black,
  urlcolor=blue!55!black
}
\newtheorem{theorem}{Theorem}[section]
\newtheorem{proposition}[theorem]{Proposition}
\newtheorem{lemma}[theorem]{Lemma}
\newtheorem{corollary}[theorem]{Corollary}
\theoremstyle{definition}

\theoremstyle{remark}
\newtheorem{remark}[theorem]{Remark}
\newcounter{algorithm}
\renewcommand{\thealgorithm}{\arabic{algorithm}}

\makeatletter
\newcommand\blfootnote[1]{%
  \begingroup
  \renewcommand\thefootnote{}%
  \long\def\@makefntext##1{\noindent ##1}%
  \footnotetext{#1}%
  \addtocounter{footnote}{-1}%
  \endgroup
}
\makeatother

\title{\textbf{Weighted Monophonic-Convex Optimization on Chordal Graphs via Clique-Tree Dynamic Programming}}
\author{Tian Zhang, Xiaonan Fang, Zhirong Su}
\date{}
\begin{document}
\maketitle
\blfootnote{%
T. Zhang, X. Fang, and Z. Su are with Shandong Management University, Jinan 250357, China.  T. Zhang was also with Tsinghua University,
Beijing 100084, China, during this work. \\
Emails:\texttt{~tianzhang@sdnu.edu.cn, fangxn@sdmu.edu.cn, suzhirong007@163.com}.%
}
\begin{abstract}
We study the count-constrained maximum-weight monophonic-convex set
problem on a chordal graph $H$ with $n$ vertices. Given a designated
vertex set $A\subseteq V(H)$ and vertex weights, the goal is to compute
the maximum weight of a monophonically convex set at every possible
intersection size with $A$. We give an exact dynamic program on a rooted
clique tree. Its boundary-compressed states retain only vertices that
appear in parent or child separators; private vertices are optimized
through count-indexed weight profiles. The maximum boundary size $\beta$
is independent of the clique tree and its rooting, and equals the clique
number of the subgraph induced by the non-simplicial vertices. The
algorithm runs in $O(2^\beta n^3)$ time and $O(2^\beta n^2)$ space. Its
recurrence combines child profiles by max-plus convolution and uses the
fact that at most one child can be active, allowing sequential
aggregation without prefix--suffix recombination. The recurrence computes
the profile exactly. Any exact representation preserving all
external-completion responses can require
$2^\beta(s+1)$ distinct state classes, where $s$ is the number of
designated private vertices. For exact child-profile aggregation,
we establish $\Omega(n)$-bit one-way communication lower bounds, even on
paths with $\beta=2$. The fixed-cardinality decision problem is
NP-complete on split graphs with nonnegative integer weights, while
scalarization can miss an arbitrarily large fraction of profile entries,
even on equal-weight paths. Exhaustive comparisons and exact-weight tests
assess the implementation, while controlled experiments and scalability
studies examine the effects
of clique-tree shape and boundary size. We also compare the
method with the existing algorithm for unconstrained maximum-weight
monophonic-convex set optimization. The project is available at
\url{https://github.com/T98764321/weighted-monophonic-convex-chordal}.
\end{abstract}


\section{Introduction}
Graph convexity provides a framework for studying vertex sets closed
under prescribed path systems. In monophonic convexity, a set contains
every vertex on every induced path between two of its vertices. Farber
and Jamison established the foundational theory of convexity in graphs
and hypergraphs, including local characterizations that are
particularly useful for chordal graphs
\cite{FarberJamison1986,FarberJamison1987}. On chordal graphs,
monophonic convexity defines a convex geometry, bringing extreme-vertex
arguments and clique-tree structure into the study of these sets.

\subsection{Related work}
Research on monophonic convexity has considered several structural
parameters. Dourado, Protti, and Szwarcfiter studied the monophonic
convexity number, monophonic number, and monophonic hull number
\cite{DouradoProttiSzwarcfiter2010}. Dourado, Ponciano, and da Silva
studied monophonic rank and monophonic convex independence
\cite{DouradoPoncianoSilva2022}. Convexities defined by induced paths
of bounded length have also been investigated, although they differ
from the full monophonic convexity considered here
\cite{GutierrezProttiTondato2023}. For a broader account of graph
classes characterized by convex geometries, see the survey of Dourado
et al.~\cite{DouradoEtAl2025}. Recent algorithmic work on monophonic
half-spaces addresses separation, learning, and compression.
Elaroussi, Nourine, and Vilmin gave a polynomial-time algorithm for
half-space separation~\cite{ElaroussiNourineVilmin2024}. Bressan
et al. developed structural and algorithmic results for learning and
compressing monophonic half-spaces, including polynomial-time
empirical-risk minimization
\cite{BressanChepoiEspositoThiessen2025}. These results concern
separation and learning tasks rather than weighted optimization over
monophonic-convex sets.

Maximum-weight convex-set optimization has been studied on several
structured graph classes. Tree problems include constrained-subtree optimization
\cite{AghezzafMagnantiWolsey1995}. For rooted trees, Faigle and Kern
gave an $O(n^4)$ dynamic program for fixed-cardinality maximum-weight
ideals. They also proved NP-completeness for general posets, even at
height one~\cite{FaigleKern1994}. For split graphs, Cardinal, Doignon, and Merckx obtained
polynomial-time optimization through shelling antimatroids
\cite{CardinalDoignonMerckx2017}. Their subsequent work gave the first
polynomial-time algorithm for the unconstrained maximum-weight
monophonic-convex set problem on arbitrary chordal graphs
\cite{CardinalDoignonMerckx2019}. It is the closest algorithmic
precursor to our setting.
Its rooted-poset formulation uses Picard's maximum-closure framework
\cite{Picard1976}. More broadly, Eppstein studied parametric
maximum-weight closure~\cite{Eppstein2018}. Such scalar parametric
optimization does not compute the full count-indexed profile. Aklouche, Berg\'e, and Habib surveyed maximum-weight problems for
several graph convexities and gave new algorithms for PQ-trees, proper
interval graphs, interval graphs, and threshold graphs~\cite{AkloucheBergeHabib2026}.
Their discussion of chordal graphs
refers to the Cardinal--Doignon--Merckx (CDM) algorithm.

\subsection{Problem and contributions}
Let $H$ be a chordal graph, let $A\subseteq V(H)$ be a designated
vertex set, and let $w:V(H)\to\mathbb R$ be a weight function. Write
$w(R)=\sum_{v\in R}w(v)$ for the total weight of a vertex set $R$.
The goal is to compute, for every integer $q$, 
\[
F_{H,A,w}(q)=\max\{w(R):R\subseteq V(H)\text{ is monophonically
convex},\ |A\cap R|=q\},
\]
with value $-\infty$ when the constraint is infeasible. The output is
the complete profile indexed by the intersection with an arbitrary
prescribed set $A$, rather than a single unconstrained optimum. We first
record a complexity boundary for the fixed-cardinality decision version.

\begin{theorem}[NP-completeness on split graphs]
\label{thm:split-graph-np-hardness}
Given a split graph $H$, nonnegative integer weights
$w:V(H)\to\mathbb Z_{\ge0}$, and integers $q,B$, deciding whether
there is a monophonically convex set $R\subseteq V(H)$ such that
$|R|=q$ and $w(R)\ge B$ is NP-complete. This remains true when the
counted set is $A=V(H)$, so it is a special case of the profile problem
$F_{H,A,w}$.
\end{theorem}
The reduction and the parameterized lower-bound proofs are given in
Appendix~\ref{app:split-hardness}.

\begin{corollary}
The fixed-cardinality problem is W[1]-hard when parameterized by $q$.
Under the Exponential Time Hypothesis (ETH), it admits no algorithm
with running time
$f(q)N^{o(\sqrt q)}$, where $N=|V(H)|$.
\label{cor:split-graph-parameterized-lower-bounds}
\end{corollary}
The same reduction gives the parameterized lower bounds. After isolated
vertices are removed from the Clique instance, the constructed
split graph satisfies $\beta(H)=|V(G)|$. The reduction therefore does
not establish hardness for bounded $\beta$, motivating an algorithmic
approach based on small clique-tree boundaries.

Our contributions are as follows.
\begin{itemize}
\item We develop a rooted clique-tree recurrence in which each node is
summarized by a boundary signature and its private vertices are eliminated
into count-indexed profiles. The unique-active-child property permits
sequential max-plus aggregation of the child tables. This yields an
algorithm with $O(2^\beta n^3)$ running time and $O(2^\beta n^2)$
space, where $n=|V(H)|$ and $\beta$ is the maximum boundary size.
\item We characterize $\beta$ directly from the maximal cliques and
identify it with the clique number of the subgraph induced by the
non-simplicial vertices. In particular, $\beta$ is independent of the
clique tree and its rooting.
\item Preserving every external-completion response can require
$2^\beta(s+1)$ inequivalent states, where $s$ is the cardinality of
the designated private-vertex set in the lower-bound construction.
Sequential child-profile aggregation also admits three distinct
$\Omega(n)$-bit one-way communication lower bounds on paths with
$\beta=2$. These bounds cover distributed nonnegative integer weights,
binary weights with a fixed designated set, and unit weights with
designated-set membership distributed across the two child subtrees.
\item An equal-weight path family shows that scalarization can omit an
arbitrarily large fraction of the profile coordinates. Independent exact
checks, controlled-parameter experiments, and high-parameter scalability
studies complement the theoretical results.
\end{itemize}

Section~\ref{sec:structure} develops the clique-tree dynamic program
and its structural foundations, including boundary compression.
Section~\ref{sec:experiments} evaluates exactness and performance, and
the Discussion relates the results to the CDM framework and examines
the role of the boundary parameter. The appendices contain extended
experimental tables (Appendix~\ref{app:extended-experimental-tables}),
a treewidth analysis of the CDM rooted-poset representation
(Appendix~\ref{app:cdm-hasse-treewidth}), details of the compact score
records used for child indexing (Appendix~\ref{app:compact-score-records}),
and proofs of the split-graph hardness results
(Appendix~\ref{app:split-hardness}).

\section{Monophonic convexity and the clique-tree dynamic program}
\label{sec:structure}

For $R\subseteq V(H)$, write $H-R$ for the subgraph induced by
$V(H)\setminus R$. The following characterization will be used
throughout.

\begin{proposition}[Component-neighborhood characterization]
\label{thm:monophonic-component-neighborhood}
A set $R\subseteq V(H)$ is monophonically convex if and only if
$N_H(C)$ is a clique for every connected component $C$ of $H-R$.
\end{proposition}
\begin{proof}
Suppose that $R$ is monophonically convex and that $N_H(C)$ contains
nonadjacent vertices $x,y$. A shortest $x$--$y$ path in
$H[C\cup\{x,y\}]$ has all its internal vertices in $C$ and is induced.
It therefore gives an induced path between two vertices of $R$ with an
internal vertex outside $R$, a contradiction.

Conversely, suppose that every component neighborhood is a clique.
Let $P$ be an induced path with endpoints in $R$ and at least one
internal vertex outside $R$. Choose a maximal consecutive block of
vertices of $P$ outside $R$, and let $x,y\in R$ be the vertices
immediately preceding and following this block on $P$. The block is
connected in $H-R$, so it lies in a component $C$ of $H-R$. Since both
$x$ and $y$ have a neighbor in this block, they belong to $N_H(C)$.
This neighborhood is a clique, so $xy\in E(H)$. The vertices $x$ and
$y$ are separated by at least one internal vertex on $P$, hence $xy$
is a chord of $P$, a contradiction. Thus every induced path between
vertices of $R$ is contained in $R$, and $R$ is monophonically convex.
\end{proof}

Let $H$ be a chordal graph, let $A\subseteq V(H)$ be the designated
set, and let $w:V(H)\to\mathbb R$ be the weight function. For each
integer $q$, define
\[
F_{H,A,w}(q)=
\max\left\{
\sum_{v\in R}w(v):
R\subseteq V(H)\text{ is monophonically convex and }
|A\cap R|=q
\right\},
\]
where the maximum over an empty family is $-\infty$. If $H$ is empty,
we define $F_{H,A,w}(0)=0$ and $F_{H,A,w}(q)=-\infty$ for $q\ne0$.
This case is handled directly. In the remainder, assume $H$ is nonempty,
so that a rooted clique tree exists.

Let $T$ be a clique tree of $H$, rooted at $\tau$. If $H$ is disconnected,
we join the clique trees of its connected components by arbitrary edges
with empty separators. These links only allow the dynamic program to
combine the components in one rooted tree. For each node $u$, write $K_u$
for its maximal clique and let
\[
S_u=K_u\cap K_{p(u)},\qquad I_u=K_u\setminus S_u,
\]
where $S_\tau=\varnothing$. Define
\[
W_u=\bigcup_{z\in V(T_u)}I_z.
\]
By the running-intersection property, the sets $I_u$ partition
$V(H)$, and
\[
W_u=I_u\;\dot\cup\!
\mathop{\dot\bigcup}_{c\in\operatorname{child}(u)}W_c.
\]
It also implies that no vertex of $W_u$ has a neighbor outside
$W_u\cup S_u$.
For later use, split the vertices introduced at $u$ into those that
occur in a child separator and those that do not:
\[
J_u=I_u\cap\bigcup_{c\in\operatorname{child}(u)}S_c,
\qquad P_u=I_u\setminus J_u,
\qquad B_u=S_u\cup J_u.
\]
Thus $K_u=B_u\,\dot\cup\,P_u$ and $B_u\subseteq W_u\cup S_u$.

\subsection{Partial solutions and boundary states}

For a node $u$ and a set $X\subseteq K_u$, a partial selection is a set
$R_u\subseteq W_u\cup S_u$ such that
\[
R_u\cap K_u=X.
\]
Let
\[
G_u=H[W_u\cup S_u],\qquad
\overline G_u=G_u-R_u.
\]
If $S_u\setminus X\ne\varnothing$, all vertices of $S_u\setminus X$
belong to one component of $\overline G_u$, since $S_u$ is a clique.
Denote this unique component by $C_u(R_u)$ and call it the boundary
component. All other components of $\overline G_u$ are internal.

A partial selection is feasible at $u$ if the following conditions
hold:
\begin{enumerate}[label=(\roman*)]
\item every internal component $C$ of $\overline G_u$ has
$N_H(C)$ a clique;
\item if the boundary component exists, its exposed neighborhood
\[
N_H(C_u(R_u))\cap(W_u\cup S_u)
\]
is a clique.
\end{enumerate}
Condition (ii) uses the exposed neighborhood because the boundary
component may merge with complement vertices on the parent side of
$S_u$. By clique-tree separation, an internal component has no
neighbors outside $W_u\cup S_u$, so its full neighborhood is already
known.

For later use, call the component containing $K_u\setminus X$ in
$\overline G_u$ the central component, when $K_u\setminus X$ is
nonempty. It is the boundary component when $S_u\setminus X$ is
nonempty. Otherwise, it is already internal and must be fully validated
at $u$.

The activity flag is
\[
a_u(R_u)=
\begin{cases}
1,&S_u\setminus X\ne\varnothing
\text{ and }N_H(C_u(R_u))\cap W_u\ne\varnothing,\\
0,&\text{otherwise}.
\end{cases}
\]
An active state therefore records a boundary component that already
has a selected neighbor in the processed interior. The clique condition
on its exposed neighborhood ensures compatibility when the subtree is
joined to its parent.

For $X\subseteq K_u$, $a\in\{0,1\}$, and an integer $q$, let
\[
D_u(X,a,q)=
\max\left\{
\sum_{v\in R_u\cap W_u}w(v):
\begin{array}{l}
R_u\subseteq W_u\cup S_u\text{ is feasible at }u,\\
R_u\cap K_u=X,\quad a_u(R_u)=a,\\
|A\cap R_u\cap W_u|=q
\end{array}
\right\}.
\]
An empty maximum is $-\infty$. The objective and count coordinates
concern only $W_u$. Vertices are charged exactly once, at the unique
clique-tree node where they belong to $I_u$.

\subsection{Projected child profiles and recurrence}

Fix a node $u$ with children $c_1,\ldots,c_d$, and put
\[
S_i=K_u\cap K_{c_i}.
\]
For a fixed $X\subseteq K_u$, a child selection must agree with $X$
on its separator:
\[
X_{c_i}\cap S_i=X\cap S_i.
\]
The projected inactive and active child profiles are
\[
E_i^X(q)=
\max_{\substack{X_c\subseteq K_{c_i}\\
X_c\cap S_i=X\cap S_i}}
D_{c_i}(X_c,0,q),
\qquad
B_i^X(q)=
\max_{\substack{X_c\subseteq K_{c_i}\\
X_c\cap S_i=X\cap S_i}}
D_{c_i}(X_c,1,q).
\]
If $X\not\subseteq S_i$, set $B_i^X(q)=-\infty$ for all $q$.
This is the active-child compatibility condition in
Lemma~\ref{lem:active-child-compatibility}.

For two profiles $f,g$, their max-plus convolution is
\[
(f\star g)(q)=\max_{q_1+q_2=q}\bigl(f(q_1)+g(q_2)\bigr).
\]
For the fixed $X$, initialize the sequential profiles by
\[
Z_0^X=\delta,\qquad O_0^X\equiv-\infty,
\]
where $\delta(0)=0$ and $\delta(q)=-\infty$ for $q\ne0$. For
$i=1,\ldots,d$, set
\[
Z_i^X=Z_{i-1}^X\star E_i^X,\qquad
O_i^X=\max\{O_{i-1}^X\star E_i^X,
                 Z_{i-1}^X\star B_i^X\}.
\]
The maximum is pointwise. The profile $Z_i^X$ covers choices in which
all first $i$ children are inactive. $O_i^X$ covers choices with
exactly one active child. Hence $Z_d^X$ and $O_d^X$ are the required
all-inactive and exactly-one-active profiles.

The vertices introduced at $u$ contribute
\[
q_0=|A\cap X\cap I_u|,\qquad
w_0=\sum_{v\in X\cap I_u}w(v).
\]
Set
\[
b_u(X)=\mathbf 1[S_u\setminus X\ne\varnothing],
\qquad
t_u(X)=\mathbf 1[X\cap I_u\ne\varnothing].
\]
For the all-inactive case, for every $s$,
\[
D_u\bigl(X,b_u(X)t_u(X),q_0+s\bigr)
\leftarrow
\max\left\{
D_u\bigl(X,b_u(X)t_u(X),q_0+s\bigr),
w_0+Z_d^X(s)
\right\}.
\]
For the exactly-one-active-child case, for every $s$,
\[
D_u\bigl(X,b_u(X),q_0+s\bigr)
\leftarrow
\max\left\{
D_u\bigl(X,b_u(X),q_0+s\bigr),
w_0+O_d^X(s)
\right\}.
\]
In every term contributing to $O_d^X$, the unique active child $c_i$
satisfies $X\subseteq S_i$ and $S_i\setminus X\ne\varnothing$.
Its boundary component therefore contains $S_i\setminus X$, and every
vertex of $X$ is adjacent to it
because $X\cup(S_i\setminus X)\subseteq K_u$. Thus all selected vertices
of $K_u$, including those in $I_u\cap S_i$, belong to the exposed
neighborhood of the child boundary component. The active child also
supplies a selected neighbor in $W_u$ to the parent central component.
Consequently, the parent activity flag is $b_u(X)$. The local count and
weight contributions from $X\cap I_u$ remain included in $q_0$ and $w_0$.
These updates are implemented by the sequential child aggregation.

At a leaf, the child convolution is the identity profile, so no
separate initialization is needed. At the root, $S_\tau=\varnothing$,
and the output is
\[
F_{H,A,w}(q)=\max_{X\subseteq K_\tau}D_\tau(X,0,q).
\]

\subsection{Structural lemmas and correctness}

By the clique-tree separation property, for an edge $uv$ with
separator $K_u\cap K_v$, vertices introduced strictly on opposite sides
of the edge are nonadjacent. In particular, interiors $W_{c_i}$ and
$W_{c_j}$ of distinct child subtrees of $u$ are anticomplete.

\begin{lemma}[Restriction to a child subtree]
\label{lem:child-restriction}
Let $R_u$ be feasible at $u$, and let $c$ be a child of $u$. Set
\[
R_c=R_u\cap(W_c\cup S_c),\qquad X_c=R_c\cap K_c.
\]
Then $R_c$ is feasible at $c$.
\end{lemma}
\begin{proof}
Consider a component $C$ of $H[W_c\cup S_c]-R_c$. If $C$ is internal
at $c$, it does not meet $S_c\setminus X_c$. By the separator property,
any path in the complement from $C$ to a vertex outside $W_c\cup S_c$
must first leave the child side through an unselected vertex of $S_c$.
Such a path would require a vertex of $S_c\setminus X_c$ adjacent to
$C$. But no vertex of this set is adjacent to $C$; otherwise it would
lie in the same component of $H[W_c\cup S_c]-R_c$. Thus $C$ remains
a component in the parent region. It cannot be the parent central
component. Any path from $C$ to the parent central component would have
to leave the child side through a vertex of $S_c\setminus X_c$, but no
such vertex is adjacent to $C$. Hence $C$ is internal at
$u$, and $N_H(C)$ is a clique by feasibility of $R_u$.

Now suppose that $C=C_c(R_c)$ is the boundary component at $c$. Then
$S_c\setminus X_c\ne\varnothing$, and this set is contained in
$K_u\setminus X$. Hence $C$ lies in the central component at $u$.
Every vertex of $N_H(C)\cap(W_c\cup S_c)$ is selected: an unselected
neighbor in this region would belong to the same component $C$. Moreover,
such a selected neighbor also belongs to the neighborhood of the parent
central component. Since $W_c\cup S_c\subseteq W_u\cup S_u$, the
exposed neighborhood of $C$ is contained in the parent central
component's exposed neighborhood when it is a boundary component, and
in its full neighborhood when it is internal. Both are cliques by
feasibility at $u$. Thus the child boundary condition also holds.
\end{proof}

\begin{lemma}[At most one active child]
\label{lem:unique-active-child}
Let $R_u$ be feasible at $u$, with $R_u\cap K_u=X$. Among the
restrictions of $R_u$ to the child subtrees, at most one is active.
\end{lemma}
\begin{proof}
Suppose distinct children $c_i,c_j$ are active. Their boundary components
meet $S_i\setminus X$ and $S_j\setminus X$, respectively. Both sets lie
in the clique $K_u\setminus X$, so these boundary components belong to
the same central component at $u$. By activity, this component has
selected neighbors $y_i\in W_{c_i}$ and $y_j\in W_{c_j}$. The child
interiors are anticomplete, so $y_iy_j\notin E(H)$. This contradicts
the clique condition for the central component at $u$, using its
exposed neighborhood if it is the parent boundary component and its
full neighborhood if it is internal.
\end{proof}

\begin{lemma}[Active-child compatibility]
\label{lem:active-child-compatibility}
Consider a feasible set $R_u$ satisfying $R_u\cap K_u=X$. If its
restriction to child $c_i$ is active, then $X\subseteq S_i$.
\end{lemma}
\begin{proof}
Suppose that $x\in X\setminus S_i$. The active child's boundary
component contains a vertex $s\in S_i\setminus X$, and $xs\in E(H)$
because $x,s\in K_u$. Hence $x$ is a neighbor of the central component
at $u$. Activity also gives a selected vertex $y\in W_{c_i}$ adjacent
to that component. By clique-tree separation, $x$ and $y$ are
nonadjacent: $x$ lies outside the child side of the separator $S_i$,
whereas $y$ lies strictly inside it. Thus the neighborhood of the
central component at $u$ contains two nonadjacent vertices. This
contradicts its clique condition, whether the central component is
the parent boundary component or an internal component.
\end{proof}

\begin{lemma}[Sequential aggregation of child profiles]
\label{lem:sequential-child-aggregation}
Let $E_1,\ldots,E_d$ and $B_1,\ldots,B_d$ be child profiles, where
$E_i$ describes an inactive child and $B_i$ an active child. Define
$Z_0=\delta$, $O_0\equiv-\infty$, and
\[
Z_i=Z_{i-1}\star E_i,\qquad
O_i=\max\{O_{i-1}\star E_i, Z_{i-1}\star B_i\}.
\]
Then $Z_i$ is the optimum profile over choices in which all of the
first $i$ children are inactive, and $O_i$ is the optimum profile over
choices in which exactly one of the first $i$ children is active.
\end{lemma}
\begin{proof}
The assertion holds for $i=0$ by the initialization. For the induction
step, an all-inactive choice among the first $i$ children consists of an
all-inactive choice among the first $i-1$ children followed by an
inactive choice for child $i$, giving $Z_i=Z_{i-1}\star E_i$.
A choice with exactly one active child either has that active child among
the first $i-1$, followed by an inactive child $i$, or has child $i$
active and all previous children inactive. These disjoint cases give
$O_i=\max\{O_{i-1}\star E_i,Z_{i-1}\star B_i\}$.
The induction establishes both profile interpretations.
\end{proof}

\paragraph{External response.}
For a node $u$, a boundary signature $Y\subseteq B_u$, an activity
flag $a\in\{0,1\}$, a count $q$, and a fixed external selection
$C\subseteq V(H)\setminus(W_u\cup S_u)$, define
\begin{equation}\label{eq:external-response}
\mathcal R_u(Y,a,q;C)=
\max\left\{w(R_u\cap W_u):
\begin{array}{l}
R_u\subseteq W_u\cup S_u,\quad R_u\text{ is feasible at }u,\\
R_u\cap B_u=Y,\quad a_u(R_u)=a,\\
|A\cap R_u\cap W_u|=q,\\
R_u\cup C\text{ is monophonically convex}
\end{array}\right\},
\end{equation}
where an empty maximum is $-\infty$. All vertices outside
$W_u\cup S_u$ that do not belong to $C$ are understood to be
unselected. Since $B_u=S_u\cup J_u\subseteq W_u\cup S_u$, the
intersection $R_u\cap B_u$ is well defined.

\begin{theorem}[Sufficiency of the compressed boundary state]
\label{thm:external-response-sufficiency}
Fix a node $u$, a boundary signature $Y\subseteq B_u$, an activity
flag $a\in\{0,1\}$, and an external selection
$C\subseteq V(H)\setminus(W_u\cup S_u)$. Any two partial selections
$R_u,R'_u$ that are feasible at $u$ and satisfy
\[
R_u\cap B_u=R'_u\cap B_u=Y,\qquad
 a_u(R_u)=a_u(R'_u)=a
\]
have identical external feasibility responses:
\[
R_u\cup C\text{ is monophonically convex}
\quad\Longleftrightarrow\quad
R'_u\cup C\text{ is monophonically convex}.
\]
Consequently, for every fixed $q$, retaining only the maximum weight
among locally feasible partial selections with state $(Y,a,q)$
preserves the response to every external selection $C$.
\end{theorem}
\begin{proof}
Every internal component of either partial complement has no neighbor
outside $W_u\cup S_u$. Its neighborhood is therefore already a clique,
and it cannot be affected by $C$. The only component that can interact
with the unprocessed side is the boundary component, when it exists.
Any path from the processed region to a vertex outside $W_u\cup S_u$
must pass through the separator $S_u$. Among the separator vertices,
exactly $S_u\setminus Y$ remain unselected and belong to the boundary
component. Consequently, an outside complement component joins the
boundary component if and only if it has a path to one of these vertices
in the complement after the external selection is fixed. This condition
is determined by the graph, $Y$, and $C$. It does not depend on the
internal structure of the chosen partial selection.

Suppose first that the common activity flag is zero and the boundary
component exists. Then $S_u\setminus Y\ne\varnothing$. No selected
vertex of $I_u$ can occur: every vertex of $I_u$ is adjacent to every
vertex of $S_u\setminus Y$, so such a selected vertex would be a
selected neighbor in $W_u$ of the boundary component and would make
the state active. By the definition of activity, there are no other
selected neighbors of the boundary component in $W_u$. Its exposed
neighborhood on the processed side is consequently exactly
$Y\cap S_u$. The clique condition after adding the outside part thus
depends only on $Y$ and $C$.

Suppose next that the common activity flag is one. The boundary
component has a selected neighbor in $W_u$. By clique-tree separation,
any selected neighbor contributed by the unprocessed side is
nonadjacent to that vertex. Hence the merged component has a clique
neighborhood precisely when the outside part contributes no selected
neighbor to it. Whether this occurs is determined by $Y$ and $C$.
Finally, if the boundary component does not exist, then
$S_u\setminus Y=\varnothing$ and every complement component in the
processed region is internal. No external completion can affect it.
In all cases the external feasibility response is independent of the
particular partial selection, proving the theorem.

For fixed $(Y,a,q)$, let $M_u(Y,a,q)$ be the maximum local weight over
all partial selections satisfying the first four constraints in
\eqref{eq:external-response}. The equivalence just proved shows that
$\mathcal R_u(Y,a,q;C)$ is either $M_u(Y,a,q)$ or $-\infty$, with the
choice determined solely by $Y,a,C$. Thus replacing all representatives
of a state by one of maximum weight preserves every external response.
\end{proof}

\begin{theorem}[Correctness of the clique-tree dynamic program]
\label{thm:clique-tree-convex-dp-correct}
For every nonempty chordal graph $H$, every $A\subseteq V(H)$, every
weight function $w:V(H)\to\mathbb R$, and every rooted clique tree, the
root profile satisfies
\[
\max_{X\subseteq K_\tau}D_\tau(X,0,q)=F_{H,A,w}(q)
\]
for every integer $q$.
\end{theorem}
\begin{proof}
We prove by induction from the leaves toward the root that the table
$D_u$ contains exactly the locally feasible partial selections
satisfying the first four constraints in~\eqref{eq:external-response},
with the maximum objective value retained for each triple $(X,a,q)$.
Theorem~\ref{thm:external-response-sufficiency} shows that the external
feasibility response depends only on the compressed boundary signature
and activity flag. Since count contributions are combined additively,
retaining the maximum weight for each boundary state and count loses no
information needed by an ancestor.

Fix $u$ and $X\subseteq K_u$. A compatible child selection must agree
with $X$ on its separator. By Lemma~\ref{lem:child-restriction}, every
feasible parent selection restricts to feasible child selections. The
child interiors are pairwise anticomplete, and any connection between
two child sides must pass through $K_u\setminus X$. Consequently, every
component not meeting the central component is confined to one child
side. The only component that can combine contributions from different
children is the central component containing $K_u\setminus X$, when this
set is nonempty.

We first establish soundness. Take feasible child selections that agree
with $X$ on their separators and combine them with the entire selection
$X$. Every component other than the central component remains within
one child side and is validated by the corresponding child state. The
recurrence admits either the all-inactive case or a case with exactly
one active child $c_i$, and in the latter case it requires
$X\subseteq S_i$. If $K_u\setminus X$ is nonempty and all children
are inactive, the central component has no selected neighbor in a child
interior. Its selected neighbors in $W_u\cup S_u$ are therefore
contained in $X$, which is a clique. If $K_u\setminus X$ is empty, there is no central component to check.
In this case $X=K_u$, so every child separator is contained in $X$;
no child boundary component exists. All complement components are
confined to individual child regions and are already validated by the
corresponding child states. Now suppose that the recurrence uses an
active child $c_i$. The
compatibility condition gives $X\subseteq S_i$, and activity gives
$S_i\setminus X\ne\varnothing$. The child boundary component contains
$S_i\setminus X$. Since
$X\cup(S_i\setminus X)\subseteq K_u$, every vertex of $X$ is adjacent
to this component and therefore belongs to its exposed neighborhood.
Any selected vertex in $W_{c_i}$ adjacent to the parent central
component is also adjacent to the child boundary component: the child
separator is the only route from the child interior to the rest of
the clique tree. The other children are inactive and supply no
selected neighbor to the parent central component. It follows that
the selected neighborhood of the parent central component is
contained in the exposed neighborhood of the active child's boundary
component. The latter is a clique by child feasibility, so the parent
central component satisfies its required clique condition, whether
it is the parent boundary component or an internal component.

For the activity update, the all-inactive combination has a selected
neighbor in $W_u$ precisely when $X\cap I_u\ne\varnothing$ and the
parent boundary exists. This gives the flag $b_u(X)t_u(X)$. In an
active-child combination, the child supplies a selected neighbor in
$W_u$; hence the parent flag is one exactly when its boundary exists,
giving $b_u(X)$, as specified by the activity update in the recurrence.

For completeness, take any feasible partial selection at $u$. In
particular, if $K_u\setminus X=\varnothing$, then $X=K_u$ and
$S_i\setminus X=\varnothing$ for every child, so every child is
necessarily inactive. Its restrictions to the child sides are feasible by
Lemma~\ref{lem:child-restriction}, and they agree with $X$ on their
separators. If two children were active, their boundary components
would merge through the clique $K_u\setminus X$ and contribute selected
neighbors from two anticomplete child interiors to the same central
component, contradicting its clique-neighborhood condition. Hence at
most one child is active. If child $c_i$ is active, the
active-child-compatibility lemma forces $X\subseteq S_i$. The partial
selection is therefore represented by the all-inactive recurrence
case or by exactly one active-child case. This proves completeness.

Finally, $W_u$ is the disjoint union of $I_u$ and the child interiors.
The count and weight contributions therefore add, and max-plus
convolution computes the best value for each total count. At the root,
$S_\tau=\varnothing$, so every complement component is internal and the
partial feasibility conditions are exactly the global component-neighborhood
condition of Proposition~\ref{thm:monophonic-component-neighborhood}.
The root profile is therefore $F_{H,A,w}$.
\end{proof}

\subsection{Private-vertex compression}
\label{subsec:private-compression}

We retain only vertices appearing in a parent or child separator and
optimize the remaining private vertices separately. Thus $B_u$ consists
of the vertices in the current clique
that occur in at least one incident separator, while $P_u$ contains
the others. Put
\[
\beta=\max_{u\in V(T)}|B_u|.
\]
Although defined from a rooted clique tree, this parameter is
independent of the clique tree and its rooting. Let $\mathcal K(H)$
denote the set of maximal cliques of $H$.

\begin{proposition}[Graph-invariant characterization of the boundary]
\label{prop:boundary-graph-invariant}
For every clique tree $T$ of $H$, every rooting of $T$, and every node
$u$ with maximal clique $K_u$, its boundary set satisfies
\[
B_u=K_u\cap\bigcup_{\substack{K'\in\mathcal K(H)\\K'\ne K_u}}K'.
\]
Consequently,
\[
\displaystyle
\beta(H)=\max_{K\in\mathcal K(H)}
\left|K\cap\bigcup_{\substack{K'\in\mathcal K(H)\\K'\ne K}}K'\right|.
\]
In particular, $\beta(H)$ is independent of the clique tree and its
rooting, and it can be computed directly from the maximal cliques.
Moreover, every clique-tree separator has size at most $\beta(H)$,
and $\beta(H)\le\omega(H)$.
\end{proposition}
\begin{proof}
By the definitions of $S_u$, $I_u$, $J_u$, and $B_u$,
\[
B_u=\bigcup_{v\in N_T(u)}(K_u\cap K_v).
\]
This identity holds at the root as well, where the parent separator is
empty. The right-hand side is contained in the union of the intersections
of $K_u$ with all other maximal cliques. Conversely, suppose that
$x\in K_u\cap K'$ for another maximal clique $K'$. By the
running-intersection property, the maximal cliques containing $x$ induce
a connected subtree of $T$. The first edge on the path from $u$ to the
node corresponding to $K'$ therefore has both endpoints containing
$x$. Hence $x\in K_u\cap K_v$ for some neighbor $v$ of $u$. This proves
the displayed identity and the graph-invariant formula. Every edge
separator is contained in the corresponding endpoint boundary set,
which gives the lower bound. The upper bound follows from
$B_u\subseteq K_u$.
\end{proof}

\begin{proposition}[Non-simplicial-core characterization of $\beta$]
\label{prop:beta-core}
Let $C(H)$ be the set of non-simplicial vertices of a chordal graph $H$,
and let $H^\circ=H[C(H)]$. Then
\[
\beta(H)=\omega(H^\circ).
\]
In particular, $\beta(H)\le 2$ if and only if $H^\circ$ is a forest.
\end{proposition}
\begin{proof}
A vertex of a chordal graph is simplicial if and only if it belongs to
exactly one maximal clique. Indeed, if $v$ is simplicial, then $N[v]$
is a clique and is the unique maximal clique containing $v$. Conversely,
if $v$ belongs to a unique maximal clique $K$, every edge incident with
$v$ lies in a maximal clique containing $v$, so every neighbor of $v$
belongs to $K$. Hence $v$ is simplicial. Thus the set of vertices
belonging to at least two maximal cliques is exactly $C(H)$.
By Proposition~\ref{prop:boundary-graph-invariant},
\[
\beta(H)=\max_{K\in\mathcal K(H)}|K\cap C(H)|.
\]
Each set $K\cap C(H)$ is a clique of $H^\circ$, which gives
$\beta(H)\le\omega(H^\circ)$. Conversely, every clique of
$H^\circ$ is a clique of $H$ and is contained in a maximal clique
$K$ of $H$. Therefore its size is at most $|K\cap C(H)|$, proving
the reverse inequality.

The graph $H^\circ$ is chordal because it is induced in $H$. A chordal
graph with clique number at most two is triangle-free and hence acyclic.
Any cycle of length at least four has a chord, and repeated chord
splitting would produce a triangle. Thus $\omega(H^\circ)\le2$
if and only if $H^\circ$ is a forest.
\end{proof}

For a tree, every induced subgraph of the non-simplicial core is a forest,
so $\beta(H)\le 2$. For a complete graph, every vertex is simplicial and
$\beta(H)=0$. The parameter can nevertheless be large on chordal graphs.
For example, let $X$ be an $r$-clique and let $x_1,\ldots,x_t$ be pairwise
nonadjacent vertices, each adjacent to every vertex of $X$, where
$t\ge2$. The maximal cliques are $X\cup\{x_i\}$, and every vertex
of $X$ is non-simplicial. Thus $H^\circ=H[X]$ and $\beta(H)=r$.
Consequently, the small value on trees reflects the structure of their
non-simplicial core, not a general bound for chordal graphs.

The same characterization gives a direct way to compute the parameter.
If $c(v)$ denotes the number of maximal cliques containing $v$, then
\[
\beta(H)=\max_{K\in\mathcal K(H)}
  |\{v\in K:c(v)\ge2\}|.
\]
Given a clique tree, all clique incidences can be counted in
$O(n+|E(H)|)$ time. To see this, root the tree and, for each nonroot
node $u$, choose $x_u\in I_u$. The sets $I_u$ partition $V(H)$, and
$x_u\notin S_u$. Map each incidence $(u,v)$ with $v\in S_u$ to the
edge $x_uv$. These edges are distinct: otherwise, the running-intersection
property would force each of $u$ and $u'$ to be an ancestor of the
other. Hence
$\sum_{u\ne\tau}|S_u|\le |E(H)|$, and consequently
\[
\sum_{u\in V(T)}|K_u|
= n+\sum_{u\ne\tau}|S_u|
\le n+|E(H)|.
\]
Counting the incidences $c(v)$ and scanning the maximal cliques therefore
computes $\beta(H)$ in $O(n+|E(H)|)$ time, once a clique tree is given.

For $Y\subseteq B_u$, $a\in\{0,1\}$, and an integer $q$, define the
compressed table
\[
\widehat D_u(Y,a,q)=
\max_{Z\subseteq P_u}D_u(Y\cup Z,a,q).
\]
The maximum is $-\infty$ when no such partial selection exists. Since
$S_u\subseteq B_u$, the parent needs only the boundary signature $Y$;
the choice on $P_u$ can be aggregated once its effect on the activity
flag and the designated-set count has been accounted for.

For this purpose, define the private-vertex profiles
\[
\Phi_u(k)=\max\{w(Z):Z\subseteq P_u,\ |A\cap Z|=k\},
\]
and
\[
\Psi_u(k)=\max\{w(Z):\varnothing\ne Z\subseteq P_u,
                         \ |A\cap Z|=k\}.
\]
Write the weights on $A\cap P_u$ in nonincreasing order as
$a_1\ge\cdots\ge a_t$, and put
\[
c_u=\sum_{v\in P_u\setminus A}\max\{w(v),0\}.
\]
Then
\[
\Phi_u(k)=c_u+\sum_{j=1}^{k}a_j\quad(0\le k\le t),
\]
where the empty sum is zero. For $k\ge1$, $\Psi_u(k)=\Phi_u(k)$. For
$k=0$, if $P_u\setminus A=\varnothing$, then $\Psi_u(0)=-\infty$;
otherwise
\[
\Psi_u(0)=\begin{cases}
\displaystyle\sum_{v\in P_u\setminus A,\ w(v)>0}w(v),
   &\text{if some such vertex has positive weight},\\[2mm]
\displaystyle\max_{v\in P_u\setminus A}w(v),&\text{otherwise}.
\end{cases}
\]
These profiles are computed by sorting the weights on $A\cap P_u$.
their construction takes $O(|P_u|\log |P_u|)$ time.

Fix $u$ and a signature $Y\subseteq B_u$. For a child $c_i$, write
$S_i=K_u\cap K_{c_i}$. Since $S_i\subseteq B_u$, define the projected
child profiles by
\[
E_i^Y(q)=\max_{\substack{Y_c\subseteq B_{c_i}\\
                         Y_c\cap S_i=Y\cap S_i}}
             \widehat D_{c_i}(Y_c,0,q),\qquad
\operatorname{Act}_i^Y(q)=\max_{\substack{Y_c\subseteq B_{c_i}\\
                         Y_c\cap S_i=Y\cap S_i}}
             \widehat D_{c_i}(Y_c,1,q).
\]
If $Y\not\subseteq S_i$, set $\operatorname{Act}_i^Y\equiv-\infty$.
The projected inactive profile need not be discrete concave, even when
$H$ is a tree and $\beta(H)=2$. For example, let
$H=P_5$ with vertices $v_0,v_1,v_2,v_3,v_4$ in path order, and take the clique tree path
$K_0-K_c-K_2-K_3$, rooted at $K_0=\{v_0,v_1\}$. Its non-simplicial
core is the path $v_1-v_2-v_3$, so $\beta(H)=2$. Let $c$ be the child with
$K_c=\{v_1,v_2\}$, so that
$S_c=\{v_1\}$, $B_c=\{v_1,v_2\}$, and
$W_c=\{v_2,v_3,v_4\}$. Take
$A=\{v_2,v_3,v_4\}$ and weights
$w(v_2)=w(v_4)=0$, $w(v_3)=10$, with all other weights zero.
For the parent signature $Y=\{v_1\}$, the two compatible child
signatures are $Y_c=\{v_1\}$ and $Y_c=\{v_1,v_2\}$. For $Y_c=\{v_1\}$, the profile
$\widehat D_c(Y_c,0,\cdot)$ is finite only at count zero, with value
zero. For $Y_c=\{v_1,v_2\}$, its values at counts $1,2,3$ are
$0,10,10$. Consequently,
\[
E_1^{Y}(0),E_1^{Y}(1),E_1^{Y}(2),E_1^{Y}(3)
=(0,0,10,10),
\]
whose successive differences are $0,10,0$. Thus the concavity of the
private-vertex profile $\Phi_u$ does not extend to projected child
profiles. The loss of discrete concavity occurs under projection over
compatible child signatures. Consequently, projected profiles cannot in
general be convolved using algorithms that require discrete concavity.

Initialize
\[
Z_0^Y=\delta,\qquad O_0^Y\equiv-\infty,
\]
and for $i=1,\ldots,d$ compute
\[
Z_i^Y=Z_{i-1}^Y\star E_i^Y,\qquad
O_i^Y=\max\{O_{i-1}^Y\star E_i^Y,
                 Z_{i-1}^Y\star \operatorname{Act}_i^Y\}.
\]
By Lemma~\ref{lem:sequential-child-aggregation}, $Z_d^Y$ combines
all-inactive children and $O_d^Y$ combines choices with exactly one
active child.

Set
\[
b(Y)=\mathbf 1[S_u\setminus Y\ne\varnothing],\quad
q_J=|A\cap Y\cap J_u|,\quad
w_J=\sum_{v\in Y\cap J_u}w(v).
\]
The compressed recurrence has the following three all-inactive-child
cases. Every displayed profile is shifted in its count by $q_J$ and in
its weight by $w_J$ when these shifts are shown explicitly.
\begin{enumerate}[label=(\roman*)]
\item If $b(Y)=0$, the parent boundary component does not exist. The
      contribution to $\widehat D_u(Y,0,\cdot)$ is
      $w_J+\Phi_u\star Z_d^Y$, with count shift $q_J$.
\item If $b(Y)=1$ and $Y\cap J_u\ne\varnothing$, a selected vertex
      of $J_u$ already activates the parent boundary component. The
      contribution to $\widehat D_u(Y,1,\cdot)$ is
      $w_J+\Phi_u\star Z_d^Y$, with count shift $q_J$.
\item If $b(Y)=1$ and $Y\cap J_u=\varnothing$, the empty choice on
      $P_u$ leaves the parent inactive, whereas every nonempty choice
      activates it. The contributions are $Z_d^Y$ to
      $\widehat D_u(Y,0,\cdot)$ and $\Psi_u\star Z_d^Y$ to
      $\widehat D_u(Y,1,\cdot)$, with no local count or weight shift.
\end{enumerate}
For the exactly-one-active-child case, the choice on $P_u$ must be
empty, and the contribution to
$\widehat D_u(Y,b(Y),\cdot)$ is
\[
w_J+O_d^Y,
\]
with count shift $q_J$. In the sequential recurrence, incompatible
children have $\operatorname{Act}_i^Y\equiv-\infty$, so $O_d^Y$ includes precisely the
permitted active-child choices. The active-child compatibility
condition also implies that every selected vertex of $Y\cap J_u$
lies in the child separator, so its contribution is included in the
child's exposed-neighborhood condition.

\begin{lemma}[Private-vertex independence]
\label{lem:private-vertex-independence}
For every node $u$, each vertex $p\in P_u$ has
$N_H(p)\subseteq K_u$. In particular, $P_u$ is disjoint from every
child separator and has no neighbor in any child interior. Fix a
signature $Y\subseteq B_u$ and a private selection $Z\subseteq P_u$.
If all children are inactive, changing $Z$ does not affect the
neighborhood of any noncentral internal component. Moreover, whenever
the central component exists, its selected neighborhood is contained
in $K_u$ and is therefore a clique. If the parent boundary component
exists, its activity flag is
\[
 \mathbf 1\bigl[Y\cap J_u\ne\varnothing\ \text{or}\ Z\ne\varnothing\bigr].
\]
If the parent boundary component does not exist, its activity flag is
zero. If a child is active, feasibility forces $Y\cup Z\subseteq S_c$
for that child, and hence $Z=\varnothing$.
\end{lemma}
\begin{proof}
A vertex $p\in P_u\subseteq I_u$ belongs to $K_u$ but to neither the
parent separator nor any child separator. If another maximal clique
contained $p$, the first edge on the clique-tree path from $u$ to that
clique would place $p$ in one of these separators, a contradiction.
Thus $K_u$ is the unique maximal clique containing $p$, and every
neighbor of $p$ belongs to $K_u$.

Suppose all children are inactive. A noncentral internal component
cannot contain a vertex of $K_u\setminus(Y\cup Z)$, since all such
vertices belong to the central component. It therefore has no neighbor
in $P_u$: any such neighbor would have to lie in $K_u$ and would belong
to the central component. Its neighborhood is consequently unchanged
when $Z$ changes. For the central component, any selected neighbor in
a child interior would make that child active, because vertices in a
child interior can reach the rest of the graph only through its
separator. Thus, when all children are inactive, its selected
neighborhood is contained in the selected part of $K_u$, which is a
clique. This also covers the case in which the central component is
internal because the parent boundary component does not exist.

If the parent boundary component exists, it contains the nonempty set
$S_u\setminus Y$. Every selected vertex of $Y\cap J_u$ and every
selected vertex of $Z$ is adjacent to this set, since all these
vertices belong to $K_u$. No child interior supplies a selected
neighbor when all children are inactive. The displayed activity
formula follows. If the parent boundary component does not exist, the
activity flag is zero by definition.

Finally, if a child $c$ is active, active-child compatibility gives
$Y\cup Z\subseteq S_c$. Since $P_u\cap S_c=\varnothing$, we obtain
$Z=\varnothing$.
\end{proof}

\begin{theorem}[Correctness of private-vertex compression]
\label{thm:private-compression-correct}
For every node $u$, signature $Y\subseteq B_u$, activity flag $a$, and
integer $q$, the compressed recurrence in Section~\ref{subsec:private-compression}
computes exactly
\[
\widehat D_u(Y,a,q)=
\max_{Z\subseteq P_u}D_u(Y\cup Z,a,q).
\]
Consequently, at the root,
\[
F_{H,A,w}(q)=\max_{Y\subseteq B_\tau}\widehat D_\tau(Y,0,q).
\]
\end{theorem}
\begin{proof}
We argue by induction from the leaves toward the root. Assume that the
compressed child tables are exact. For a fixed signature $Y$, a child
selection depends on the parent selection only through its trace on
$S_i$. Hence the projected profiles $E_i^Y$ and $\operatorname{Act}_i^Y$ enumerate
exactly the feasible inactive and active child choices, respectively.
By the unique-active-child lemma and the sequential aggregation lemma,
$Z_d^Y$ represents all choices in which every child is inactive, and
$O_d^Y$ represents all choices in which exactly one child is active.

Consider first the all-inactive-child case. Write
$I_u=J_u\dot\cup P_u$. The selected vertices in $Y\cap J_u$
contribute $q_J$ and $w_J$, while the remaining local selection is
$Z\subseteq P_u$. By Lemma~\ref{lem:private-vertex-independence},
all such private selections preserve the local component-neighborhood
conditions. If $S_u\setminus Y=\varnothing$, the parent activity is
zero for every $Z$, so the optimal private contribution at each count
is $\Phi_u$. If $S_u\setminus Y\ne\varnothing$ and
$Y\cap J_u\ne\varnothing$, the parent is active for every $Z$, and
again the contribution is $\Phi_u$. In the remaining case, the parent
is inactive precisely for $Z=\varnothing$ and active precisely for
nonempty $Z$. The empty choice gives the identity profile, and the
nonempty choices are represented by $\Psi_u$. These are exactly the
three all-inactive-child cases in the recurrence.

Now consider a choice with exactly one active child $c_i$. By
Lemma~\ref{lem:private-vertex-independence}, $Z=\varnothing$ and
$Y\subseteq S_i$. The active child's exposed-neighborhood condition
validates the merged central component: every selected vertex of
$K_u$ belongs to $Y\subseteq S_i$ and is adjacent to the nonempty set
$S_i\setminus Y$ in the child boundary component; any selected
neighbor from the active child interior that is adjacent to the
parent central component is also in that exposed neighborhood.
Other child interiors contribute no selected neighbor because their
states are inactive. Thus the parent activity is $b(Y)$, and the
exactly-one-active contribution is $w_J+O_d^Y$ with count shift
$q_J$, as specified.

Conversely, every feasible partial selection restricts to feasible
child selections. The unique-active-child lemma places it in either
the all-inactive case or exactly one active-child case. In the former,
its private selection is covered by the corresponding empty and
nonempty cases of the all-inactive-child recurrence. In the latter,
active-child compatibility forces it to be empty. Thus no feasible
partial selection is omitted, and the feasibility arguments for the
two cases show that every combination admitted by the recurrence is
feasible.

The selected local vertices are partitioned into $Y\cap J_u$ and the
private choice $Z\subseteq P_u$, together with the child interiors.
These pieces are disjoint, and the recurrence combines their
designated-set counts and weights using the prescribed shifts and
max-plus convolutions. It therefore computes the claimed compressed
identity at $u$. At the root, the parent separator is empty, so the
activity flag is zero and the compressed profile is the required global
profile.
\end{proof}

The boundary-compressed recurrence is summarized in
Algorithm~\ref{alg:boundary-compressed-dp}.

\begin{center}
\refstepcounter{algorithm}\label{alg:boundary-compressed-dp}
\small
\renewcommand{\arraystretch}{1.12}
\begin{tabularx}{\textwidth}{@{}r>{\raggedright\arraybackslash}X@{}}
\toprule
\multicolumn{2}{@{}l}{\textbf{Algorithm~\thealgorithm. Boundary-compressed clique-tree dynamic program}}\\
\midrule
\multicolumn{2}{@{}l}{\textbf{Input:} A chordal graph $H$, a designated set
$A\subseteq V(H)$, and weights $w:V(H)\to\mathbb R$.}\\
\multicolumn{2}{@{}l}{\textbf{Output:} The profile $F_{H,A,w}(q)$ for all integers $q$.}\\
1. & If $H$ is empty, return $F(0)=0$ and $F(q)=-\infty$ for $q\ne0$.\\
2. & Construct a clique tree $T$, choose a root $\tau$, and process its nodes in postorder. For every node $u$, compute $S_u,I_u,J_u,P_u,B_u$ from the parent and child separators.\\
3. & For each node $u$, construct the private-vertex profiles $\Phi_u$ and $\Psi_u$ from the weights on $P_u$ and the designated set $A$.\\
4. & At node $u$, initialize the compressed table $\widehat D_u(Y,a,q)=-\infty$ for every $Y\subseteq B_u$, $a\in\{0,1\}$, and count $q$.\\
5. & For each signature $Y\subseteq B_u$ and each child $c_i$ with separator $S_i=K_u\cap K_{c_i}$, form the projected profiles $E_i^Y$ and $\operatorname{Act}_i^Y$ by maximizing the already computed child table over child signatures with trace $Y_c\cap S_i=Y\cap S_i$. Set $\operatorname{Act}_i^Y\equiv-\infty$ when $Y\not\subseteq S_i$.\\
6. & Initialize $Z_0^Y=\delta$ and $O_0^Y\equiv-\infty$. For $i=1,\ldots,d_u$, update $Z_i^Y=Z_{i-1}^Y\star E_i^Y$ and $O_i^Y=\max\{O_{i-1}^Y\star E_i^Y,\,Z_{i-1}^Y\star\operatorname{Act}_i^Y\}$.\\
7. & Put $q_J=|A\cap Y\cap J_u|$, $w_J=\sum_{v\in Y\cap J_u}w(v)$, and $b(Y)=\mathbf 1[S_u\setminus Y\ne\varnothing]$. For the all-inactive-child contribution: (a) if $b(Y)=0$, update $\widehat D_u(Y,0,\cdot)$ with $w_J+\Phi_u\star Z_{d_u}^Y$, shifted in count by $q_J$; (b) if $b(Y)=1$ and $Y\cap J_u\ne\varnothing$, update $\widehat D_u(Y,1,\cdot)$ with the same shifted profile; (c) if $b(Y)=1$ and $Y\cap J_u=\varnothing$, update $\widehat D_u(Y,0,\cdot)$ with $Z_{d_u}^Y$ and $\widehat D_u(Y,1,\cdot)$ with $\Psi_u\star Z_{d_u}^Y$, without a local count or weight shift.\\
8. & Update the activity-$b(Y)$ entry from $w_J+O_{d_u}^Y$, with count shift $q_J$. This is the exactly-one-active-child case; its private selection is empty.\\
9. & After all nodes have been processed, return $F_{H,A,w}(q)=\max_{Y\subseteq B_\tau}\widehat D_\tau(Y,0,q)$.\\
\bottomrule
\end{tabularx}
\end{center}

\subsection{Complexity in the boundary parameter}
\label{subsec:boundary-complexity}

We count table-entry operations in a unit-cost word model: boundary
signatures and separator traces are atomic bit-mask keys, and arithmetic
on profile values has unit cost. The bounds are therefore operation
counts, not bit-complexity bounds for unbounded-length masks.

Let $m$ be the number of maximal cliques and let
$\beta=\max_u|B_u|$. Each node has at most $2^\beta$ boundary
signatures. Consider a parent--child edge $uc$, with separator $S_c$.
First scan the compressed child table once and group its entries by
the trace $Y_c\cap S_c$. Within each trace group, take the pointwise
maximum over child signatures to form the projected inactive and
active profiles. The scan and aggregation examine at most
$O(2^{|B_c|}n)$ child entries. Next, for each parent signature
$Y\subseteq B_u$, retrieve the group indexed by $Y\cap S_c$ and
associate its two projected profiles with that signature. This takes
$O(2^{|B_u|}n)$ time over all parent signatures. Thus the projection
index for this edge is constructed in
\[
O\bigl((2^{|B_u|}+2^{|B_c|})n\bigr)=O(2^\beta n)
\]
time. Summing over the $m-1$ tree edges gives
$O(2^\beta mn)$ total projection time.

For a fixed node $u$ and signature $Y$, each profile has at most
$n+1$ count entries. The sequential recurrence computes $Z_i^Y$ and
$O_i^Y$ using three max-plus convolutions per child: one for $Z_i^Y$,
one for $O_{i-1}^Y\star E_i^Y$, and one for
$Z_{i-1}^Y\star \operatorname{Act}_i^Y$. Its total cost is therefore
$O(d_u n^2)$. The private-profile convolution and the updates to the
output table add at most $O((d_u+1)n^2)$ time. Thus the work at $u$ is
$O(2^\beta(d_u+1)n^2)$. Since
$\sum_u d_u=m-1$ and a chordal graph has at most $n$ maximal cliques,
we obtain the following bound.

\begin{theorem}[Boundary-parameter complexity]
\label{thm:boundary-complexity}
Given a rooted clique tree of a chordal graph on $n$ vertices, the
compressed dynamic program computes the complete profile in
\[
T(n,\beta)=O(2^\beta mn^2)=O(2^\beta n^3)
\]
time and
\[
S(n,\beta)=O(2^\beta mn)=O(2^\beta n^2)
\]
space. These bounds use the standard unit-cost arithmetic model.
\end{theorem}
\begin{proof}
The time bound is obtained by summing the projection and per-signature costs
over all nodes. Each compressed node table contains at
most $O(2^\beta n)$ entries, so all node tables together use
$O(2^\beta mn)$ space. For each parent--child edge, the separator-trace
index has at most $O(2^\beta n)$ entries. The sum of these sizes over
all $m-1$ edges is $O(2^\beta mn)$, which bounds any collection of
edge indexes that may be simultaneously live. At any node, the current
output table and the sequential $Z/O$ profiles require at most
$O(2^\beta n)$ additional entries. The clique-tree traversal order,
parent/child maps, and per-node metadata use $O(m+n)$ additional space,
which is absorbed by the stated bound. Thus the peak space is
$O(2^\beta mn)$. Finally, a chordal graph on $n$ vertices has at most
$n$ maximal cliques, giving the stated expressions in terms of $n$.
\end{proof}

The following communication lower bounds use a different model from
the centralized dynamic program. Subtrees hold separate input portions
and exchange a message to compose their profiles.

\subsection{External distinguishability of boundary states}
\label{subsec:boundary-state-lower-bound}

The state bound has an exponential dependence on the number of boundary
signatures and a polynomial dependence on the count coordinate. We prove
that both coordinates are necessary in exact state representations that
preserve every external completion response.

Recall the unified response function
$\mathcal R_u(Y,a,q;C)$ from~\eqref{eq:external-response}. For a fixed
node $u$ and instance, define two compressed states to be
externally response-equivalent if their response values agree
for every admissible external selection:
\[
\begin{aligned}
(Y,a,q)\sim_u(Y',a',q')
\quad\Longleftrightarrow\quad
&\mathcal R_u(Y,a,q;C)=\mathcal R_u(Y',a',q';C)\\[-2pt]
&\text{for every }C\subseteq V(H)\setminus(W_u\cup S_u).
\end{aligned}
\]
Here the response is $-\infty$ when the corresponding state has no
locally feasible representative. States that are not equivalent are
externally distinguishable. Thus pairwise distinguishability is exactly
the assertion that the states belong to different equivalence classes.
In the construction used in the proof of
Theorem~\ref{thm:boundary-state-distinguishability}, $B_u=S_u=X$ and
$W_u=P_u=T_0\cup\{t_0\}$; the count coordinate is carried entirely
by these private vertices, and the external selections lie outside
$W_u\cup S_u$.

\begin{theorem}[Joint distinguishability of boundary signatures and counts]
\label{thm:boundary-state-distinguishability}
For every pair of integers $k\ge2$ and $s\ge1$, there exists a chordal
graph $H_{k,s}$ with a rooted clique tree and a node $u$ such that
$\beta(H_{k,s})=k$ and the $(s+1)2^k$ feasible states
\[
\bigl\{(Y,a(Y),q):Y\subseteq B_u,\ 0\le q\le s\bigr\},
\qquad
 a(Y)=\begin{cases}0,&Y=B_u,\\1,&Y\ne B_u,\end{cases}
\]
belong to distinct external-response equivalence classes. Thus, for
$n=|V(H_{k,s})|=2k+s+2$, the number of classes can be
\[
2^\beta(s+1)=2^\beta(n-2\beta-1).
\]
In particular, this is $\Omega(2^\beta n)$ when $s=\Theta(n)$.
\end{theorem}
\begin{proof}
Let $X=\{x_1,\ldots,x_k\}$ and
$T_0=\{t_1,\ldots,t_s\}$. Add three further types of vertices:
$r$, $t_0$, and $a_1,\ldots,a_k$. Make
$X\cup T_0\cup\{t_0\}$ a clique, make $X\cup\{r\}$ a clique,
and make each $a_i$ adjacent only to $x_i$. There are no other edges.
The maximal cliques are
\[
K_0=X\cup\{r\},\qquad
K_u=X\cup T_0\cup\{t_0\},\qquad
L_i=\{x_i,a_i\}\quad(1\le i\le k).
\]
Take $K_0$ as the root and make $K_u,L_1,\ldots,L_k$ its children.
For each $x_i$, the maximal cliques containing it form the connected
subtree on $K_0,K_u,L_i$, so this is a clique tree and $H_{k,s}$ is
chordal.

At node $u$ corresponding to $K_u$,
\[
S_u=X,\quad I_u=T_0\cup\{t_0\},\quad J_u=\varnothing,
\quad P_u=T_0\cup\{t_0\},\quad B_u=X.
\]
The root boundary is $X$, and each leaf boundary is $\{x_i\}$.
Consequently $\beta(H_{k,s})=k$. Moreover,
$W_u=P_u=T_0\cup\{t_0\}$ and
$G_u=H_{k,s}[W_u\cup S_u]$ is a clique.

Set $A=T_0$, give every vertex of $T_0$ weight one, and give every
other vertex weight zero. For each $Y\subseteq X$ and $0\le q\le s$,
we now exhibit a locally feasible representative with boundary
signature $Y$, activity $a(Y)$, and count $q$. If $Y=X$, choose any
$Q\subseteq T_0$ with $|Q|=q$ and set $R_u=Y\cup Q$, leaving $t_0$
unselected. The boundary component does not exist, so the activity is
zero. If $Y\ne X$ and $q=0$, set $R_u=Y\cup\{t_0\}$ and choose no
vertex of $T_0$. If $Y\ne X$ and $q>0$, choose any $Q\subseteq T_0$
with $|Q|=q$ and set $R_u=Y\cup Q$, leaving $t_0$ unselected. In the
latter two cases the boundary component exists and has a selected
neighbor in $W_u$, so the activity is one. Since $G_u$ is a clique,
all these partial selections are locally feasible. The count is exactly
$q$ in every case.

For the empty external selection, every such state has response
\begin{equation}
\mathcal R_u(Y,a(Y),q;\varnothing)=q,
\label{eq:count-state-response}
\end{equation}
since precisely $q$ vertices of $T_0$ are selected and no feasible
representative can have more than $q$ selected vertices of $A=T_0$.
Thus states with different count coordinates are distinguishable.

To distinguish different signatures, fix $i$ and take the external
selection $C_i=\{a_i\}$, leaving every other vertex outside
$W_u\cup S_u$ unselected. We claim that
\begin{equation}
\mathcal R_u(Y,a(Y),q;C_i)=
\begin{cases}
q,&x_i\in Y,\\
-\infty,&x_i\notin Y.
\end{cases}
\label{eq:joint-state-separation}
\end{equation}
If $x_i\notin Y$, then $Y\ne X$, so the boundary component exists.
Every representative of activity one has at least one selected vertex
in $T_0\cup\{t_0\}$, while activity zero is not the state under
consideration. The complement component containing $x_i$ meets the unselected part
of $X\cup T_0\cup\{t_0,r\}$. Its neighborhood contains the selected
vertex $a_i$ and at least one selected vertex of $T_0\cup\{t_0\}$.
These two vertices are nonadjacent, so the neighborhood is not a
clique. Hence no feasible external completion exists.

If $x_i\in Y$, use the representative constructed for this case,
choosing the $q$ vertices of $T_0$ as prescribed (and choosing $t_0$ exactly when
$Y\ne X$ and $q=0$). The selected vertex $a_i$ is adjacent only to
$x_i$, which is selected, so it does not join any complement component.
The component containing the unselected vertices of
$X\cup T_0\cup\{t_0\}$ has its selected neighborhood contained in
$X\cup T_0\cup\{t_0\}$, a clique. If $Y=X$, the vertex $r$ is an isolated complement component
with neighborhood $X$; otherwise it belongs to the central component.
Each unselected $a_j$ with $j\ne i$ is either isolated with
neighborhood $\{x_j\}$
when $x_j\in Y$, or belongs to the central component when
$x_j\notin Y$. Thus every complement component has a clique
neighborhood, and the external completion is monophonically convex.
Its weight is $q$. This establishes the response identity in
\eqref{eq:joint-state-separation}.

If two states have different counts, then
\eqref{eq:count-state-response} distinguishes them. If they have the
same count but different signatures, choose
$x_i\in Y\triangle Y'$. By \eqref{eq:joint-state-separation}, this
choice gives a finite response for exactly one of the two signatures.
Therefore all $(s+1)2^k$ states are pairwise externally
response-inequivalent, as claimed.
\end{proof}

\subsection{Communication complexity of exact child-profile aggregation}
\label{subsec:profile-aggregation-communication}

Theorem~\ref{thm:boundary-state-distinguishability} concerns the
number of boundary--count classes needed to preserve all external
responses. We now give a different lower bound, directly for the max-plus aggregation
performed by the clique-tree dynamic program. The construction uses
realizable child profiles of a path. In particular, it does not assume
that arbitrary sequences can occur as dynamic-programming profiles.

\begin{theorem}[One-way communication lower bound for child aggregation]
\label{thm:profile-aggregation-communication}
For every integer $\ell\ge1$, let
\[
H_\ell=u_\ell-\cdots-u_1-s-t-v_1-\cdots-v_\ell
\]
be a path rooted at its central edge-clique $\{s,t\}$, and fix
\[
A=\{u_1,\ldots,u_\ell,v_1,\ldots,v_\ell\}.
\]
Then $n=2\ell+2$ and $\beta(H_\ell)=2$. For the root state
$X=\{s,t\}$ and target count $q=\ell$, Alice receives the weights
on the left arm and Bob receives the weights on the right arm.
Any deterministic one-way protocol in which Alice sends a message to
Bob and Bob must output the exact root-state entry $D_\tau(X,0,\ell)$ for
every pair of nonnegative integer weight assignments requires at least
$\ell$ bits in the worst case.
\end{theorem}
\begin{proof}
Both parties know $H_\ell$, $A$, and the target count $q=\ell$;
only the arm weights are distributed.
Let
\[
u_\ell-\cdots-u_1-s-t-v_1-\cdots-v_\ell
\]
be the path $H_\ell$, and root at the central edge-clique $K_\tau=\{s,t\}$. The two children of the root are the edge-cliques
$\{s,u_1\}$ and $\{t,v_1\}$, each followed by its natural path of
descendant edge-cliques. Put
\[
A=\{u_1,\ldots,u_\ell,v_1,\ldots,v_\ell\}.
\]
Every maximal clique is an edge. Each internal vertex belongs to two
maximal cliques, and every maximal clique contains at most two
non-simplicial vertices. Since an internal edge has two such vertices,
$\beta(H_\ell)=2$.

Fix the root selection $X=\{s,t\}$. The separator of the left child
is $\{s\}$ and that of the right child is $\{t\}$. Since both separator
vertices are selected, an inactive partial selection on either arm
must be a prefix starting at its root endpoint. Indeed, a gap between
two selected vertices on an arm would create a complement component
with two nonadjacent selected neighbors. Conversely, every such prefix
is locally feasible, since each remaining complement component has a
one-vertex neighborhood. Thus, if the left-arm weights are
$a_1,\ldots,a_\ell$ and the right-arm weights are $b_1,\ldots,b_\ell$, the
projected inactive child profiles are exactly
\[
E_L(j)=\sum_{h=1}^{j}a_h,\qquad
E_R(j)=\sum_{h=1}^{j}b_h
\quad(0\le j\le \ell).
\]
There is no active-child contribution for this root state, because
$X$ is not contained in either child separator. The root recurrence
therefore gives
\[
D_\tau(X,0,\ell)=(E_L\star E_R)(\ell)
=\max_{0\le j\le \ell}\{E_L(j)+E_R(\ell-j)\}.
\]

We reduce the one-way problem $\mathrm{INDEX}_\ell$ to computing this
entry. Alice receives $z=(z_1,\ldots,z_\ell)\in\{0,1\}^\ell$, and Bob
receives $i\in\{1,\ldots,\ell\}$. Let
\[
M=2^{\ell+1},\qquad C=M(2\ell-1),
\]
and assign the arm weights by
\[
a_h=C+2^h z_h,\qquad
b_h=C+M\bigl(2(\ell-i)-2h+1\bigr)
\quad(1\le h\le \ell).
\]
These are nonnegative integers: the smallest possible value of the
parenthesized expression is $1-2\ell$, so $b_h\ge0$.

The resulting left profile is
\[
E_L^z(j)=Cj+F_z(j),\qquad
F_z(j)=\sum_{h=1}^{j}2^h z_h,
\]
whereas the right profile is
\[
E_R^i(\ell)
=C\ell+M\bigl(2(\ell-i)\ell-\ell^2\bigr).
\]
Consequently,
\[
\begin{aligned}
D_\tau(X,0,\ell)
&=C\ell+\max_{0\le j\le \ell}
\left\{F_z(j)+M\bigl((\ell-i)^2-(j-i)^2\bigr)\right\}.
\end{aligned}
\]
For every $j$, we have
$0\le F_z(j)\le 2^{\ell+1}-2<M$. Hence the displayed maximum is
uniquely attained at $j=i$: every other index loses at least $M$ in
the quadratic term, while the entire range of $F_z$ is smaller than
$M$. It follows that
\[
D_\tau(X,0,\ell)
=C\ell+M(\ell-i)^2+\sum_{h=1}^{i}2^h z_h.
\]
Bob knows the first two terms and can therefore recover
\[
z_i=
\left\lfloor
\frac{D_\tau(X,0,\ell)-C\ell-M(\ell-i)^2}{2^i}
\right\rfloor\bmod 2.
\]
Thus an exact one-way protocol for the root-state entry solves
$\mathrm{INDEX}_\ell$. Any two distinct strings $z,z'$ must induce
different messages: choose an index at which they differ, and Bob's
decoded bit would otherwise be the same for both inputs. Hence at
least $2^\ell$ messages are necessary, giving a worst-case communication
cost of at least $\ell$ bits.

Finally, the left profiles are all distinct as $z$ varies, since
\[
E_L^z(j)-E_L^z(j-1)=C+2^jz_j
\quad(1\le j\le \ell).
\]
The construction therefore realizes $2^\ell$ different projected
inactive profiles on a path with fixed boundary parameter two.
\end{proof}

\begin{remark}
As the left-arm weights vary in the construction of
Theorem~\ref{thm:profile-aggregation-communication}, the
realizable projected inactive profiles include $2^\ell$ distinct
profiles.
\end{remark}

\begin{theorem}[Equal-weight communication lower bound]
\label{thm:equal-weight-profile-communication}
For every integer $\ell\ge1$, there is a fixed path $H_\ell$ on
$n=16\ell+4$ vertices, with $\beta(H_\ell)=2$, and a fixed root state
$X=\{s,t\}$ such that the following communication problem requires
$\Omega(\ell)=\Omega(n)$ bits. All vertex weights are identically one,
and the total count is $Q=2\ell$. The designated set has a disjoint decomposition $A=A_L\mathbin{\dot\cup}A_R$,
where $A_L$ is contained in the left arm, $A_R$ is contained in the right
arm, and $s,t\notin A$. Alice holds $A_L$, Bob holds $A_R$, and Bob must
output the exact root-state entry $D_\tau(X,0,Q)$. Every exact deterministic
one-way protocol from Alice to Bob requires at least $\ell$ bits. The same asymptotic lower bound holds for one-way randomized
protocols with worst-case error at most $1/3$.
\end{theorem}
\begin{proof}
The graph and unit weights are public. Alice and Bob know their
respective portions $A_L$ and $A_R$ of the designated set.
Let the path consist of a left arm of $6\ell+1$ vertices, the central
edge $st$, and a right arm of $10\ell+1$ vertices:
\[
u_{6\ell+1}-\cdots-u_1-s-t-v_1-\cdots-v_{10\ell+1}.
\]
Root the clique tree at the central edge-clique $\{s,t\}$. Its two
child subtrees are the two path arms. Since the central clique contains
two non-simplicial vertices and no maximal clique contains more than
two, $\beta(H_\ell)=2$. Give every vertex weight one, and put
$Q=2\ell$.

Alice receives $z=(z_1,\ldots,z_\ell)\in\{0,1\}^\ell$. Define $Q$
positive gaps by
\[
\alpha_{2h-1}=2+2z_h,\qquad
\alpha_{2h}=4-2z_h,
\quad 1\le h\le \ell.
\]
Thus each pair sums to six and
\[
\sum_{j=1}^{Q}\alpha_j=6\ell.
\]
Alice's designated vertices on the left arm are placed at positions
$\lambda_1,\ldots,\lambda_{Q+1}$, where positions are measured from
$s$ and
\[
\lambda_1=1,\qquad
\lambda_{j+1}=\lambda_j+\alpha_j.
\]
In particular, $\lambda_{Q+1}=6\ell+1$, so all these vertices lie on
the fixed left arm. Define
\[
A_L=\{u_{\lambda_1},\ldots,u_{\lambda_{Q+1}}\}.
\]

Bob receives $i\in\{1,\ldots,\ell\}$. Put
\[
p_0=2i-2,\qquad k_0=Q-p_0=2(\ell-i+1),
\]
and define the right-arm gaps by
\[
\gamma_k=
\begin{cases}
5,&k<k_0,\\
3,&k=k_0,\\
1,&k>k_0.
\end{cases}
\quad (1\le k\le Q).
\]
Bob places his $Q+1$ designated vertices at positions
$\rho_1,\ldots,\rho_{Q+1}$, where
\[
\rho_1=1,\qquad
\rho_{k+1}=\rho_k+\gamma_k.
\]
Since
\[
\sum_{k=1}^{Q}\gamma_k
=5(k_0-1)+3+(Q-k_0)
=4k_0+Q-2\le 10\ell-2,
\]
all designated vertices lie on the fixed right arm of length $10\ell+1$.
Define
\[
A_R=\{v_{\rho_1},\ldots,v_{\rho_{Q+1}}\},
\qquad A=A_L\mathbin{\dot\cup}A_R.
\]
Thus $s,t\notin A$, each party knows its own part but not the other
party's part, and $|A|=2(Q+1)$.

We next identify the projected inactive profiles. With the root
selection $X=\{s,t\}$, the separator of each child is its endpoint
$s$ or $t$, and that endpoint is selected. By the prefix argument in the proof of
Theorem~\ref{thm:profile-aggregation-communication}, every locally
feasible partial selection on an arm is a prefix from its root endpoint. If an arm has $Q+1$ designated vertices at
successive gaps $d_1,\ldots,d_Q$, then a prefix containing exactly
$q$ designated vertices can be extended up to, but not including, the
$(q+1)$st designated vertex. Its maximum number of selected arm
vertices is $d_1+\cdots+d_q$. Since all weights are one, its projected
inactive profile is exactly this prefix sum. Hence
\[
E_L(q)=\sum_{j=1}^{q}\alpha_j,\qquad
E_R(q)=\sum_{k=1}^{q}\gamma_k,
\quad 0\le q\le Q.
\]
There is no active-child contribution for $X=\{s,t\}$, because $X$
is not contained in either child separator. The root recurrence gives
\[
D_\tau(X,0,Q)
=\max_{0\le p\le Q}
\{E_L(p)+E_R(Q-p)\}.
\]

Set $G(p)=E_L(p)+E_R(Q-p)$. For $0\le p<Q$,
\[
G(p+1)-G(p)=\alpha_{p+1}-\gamma_{Q-p}.
\]
If $p<p_0$, then $Q-p>k_0$, so $\gamma_{Q-p}=1$ and
$G(p+1)-G(p)>0$. If $p=p_0$, then $Q-p=k_0$ and
\[
G(p_0+1)-G(p_0)
=\alpha_{2i-1}-3
=2z_i-1.
\]
If $p>p_0$, then $Q-p<k_0$, so $\gamma_{Q-p}=5$ and
$G(p+1)-G(p)<0$. Consequently, the unique maximizing split is
$p_0$ when $z_i=0$ and $p_0+1$ when $z_i=1$. Moreover,
\[
G(p_0)=6(i-1)+\sum_{k=1}^{k_0}\gamma_k,
\]
which depends only on Bob's input. Therefore
\[
D_\tau(X,0,Q)=G(p_0)+z_i.
\]
Bob recovers $z_i$ by subtracting the known value $G(p_0)$.

This is a reduction from one-way $\mathrm{INDEX}_\ell$. If two distinct
strings $z,z'$ induced the same deterministic message, choose an
index $i$ at which they differ. Bob would then receive the same message
and have the same right-arm input, but the required outputs would
separate by one, a contradiction. Thus Alice needs at least $2^\ell$
distinct messages, or $\ell$ bits. For bounded-error randomized protocols,
the same decoding gives a one-way randomized protocol for
$\mathrm{INDEX}_\ell$; its standard $\Omega(\ell)$ lower bound yields the
claimed randomized bound~\cite{KushilevitzNisan1997}.
\end{proof}

\begin{theorem}[Binary-weight communication lower bound]
\label{thm:binary-weight-profile-communication}
For every integer $\ell\ge1$, let $H_\ell$ be the path
\[
u_\ell-\cdots-u_1-s-t-v_1-\cdots-v_\ell,
\]
rooted at its central edge-clique $\{s,t\}$. Then $H_\ell$ has
$n=2\ell+2$ vertices and $\beta(H_\ell)=2$. Fix the designated set
\[
A=\{u_1,\ldots,u_\ell,v_1,\ldots,v_\ell\}
\]
and the root state $X=\{s,t\}$. Suppose Alice receives the left-arm
weights and Bob receives the right-arm weights. Even when all weights belong
to $\{0,1\}$, every deterministic one-way protocol that outputs the
exact entry $D_\tau(X,0,\ell)$ requires at least $\ell$ bits. The same
$\Omega(\ell)=\Omega(n)$ lower bound holds for bounded-error randomized
one-way protocols.
\end{theorem}
\begin{proof}
The graph, designated set $A$, and target count $q=\ell$ are public.
only the arm weights are distributed. Give $s$ and $t$ weight zero.
Alice receives
$z=(z_1,\ldots,z_\ell)\in\{0,1\}^\ell$ and assigns
$w(u_h)=z_h$. Bob receives $i\in\{1,\ldots,\ell\}$ and assigns
\[
w(v_h)=b_h^{(i)}=\begin{cases}
1,&h\le \ell-i,\\
0,&h>\ell-i.
\end{cases}
\]
The two arm profiles are therefore
\[
E_L(j)=\sum_{h=1}^{j}z_h,\qquad
E_R(q)=\min\{q,\ell-i\}.
\]
By the same prefix argument as in the proof of
Theorem~\ref{thm:profile-aggregation-communication}, every locally
feasible inactive selection on an arm is a prefix. The root recurrence gives
\[
D_i:=D_\tau(X,0,\ell)
=\max_{0\le j\le \ell}
\left\{\sum_{h=1}^{j}z_h+\min\{\ell-j,\ell-i\}\right\}.
\]
For $j\le i$, the second term equals $\ell-i$, and the first term is at
most $\sum_{h=1}^{i}z_h$. For $j\ge i$, the expression is
\[
\sum_{h=1}^{i}z_h+(\ell-i)
+\sum_{h=i+1}^{j}(z_h-1),
\]
which is at most $\sum_{h=1}^{i}z_h+(\ell-i)$. Equality is attained
at $j=i$. Thus
\[
D_i=\sum_{h=1}^{i}z_h+\ell-i.
\]
Set $D_0=\ell$, which is known to Bob without communication. For
$i\ge2$, Bob can use the same message sent by Alice to simulate the
protocol on his two inputs $i$ and $i-1$. The difference satisfies
\[
z_i=D_i-D_{i-1}+1.
\]
For $i=1$, the identity $z_1=D_1-\ell+1$ gives the same decoding.
Consequently, an exact one-way protocol for the root entry would solve
$\mathrm{INDEX}_\ell$. Any two distinct strings held by Alice must induce
different messages, so at least $2^\ell$ messages, or $\ell$ bits, are
necessary.

For a bounded-error protocol, let Alice send a constant number of
independent messages generated from the same input $z$. Bob reuses
these messages to simulate the protocol on both inputs $i$ and $i-1$,
using independent Bob-side randomness for the two simulations, and
amplifies each output by repetition. With a sufficiently large
constant number of repetitions, each of the two computed entries is
correct with probability at least $9/10$. A union bound then gives a
bounded-error one-way protocol for $\mathrm{INDEX}_\ell$ by taking their
difference. Its communication is only a constant multiple of the
original protocol's cost. The standard randomized one-way lower bound
for $\mathrm{INDEX}_\ell$ is $\Omega(\ell)$~\cite{KushilevitzNisan1997},
which proves the claim.
\end{proof}

\begin{corollary}[Fixed bounded weight ranges]
For every fixed integer $W\ge1$, the same $\Omega(n)$ deterministic
and bounded-error randomized communication lower bounds hold when
weights are restricted to $\{0,1,\ldots,W\}$. They also hold when
weights are required to be positive and belong to $\{1,2\}$.
\end{corollary}
\begin{proof}
The first assertion follows because the binary-weight instances are
contained in every range $\{0,1,\ldots,W\}$ with $W\ge1$. For the
positive-weight assertion, add one to every vertex weight in the
construction. The arm weights then belong to $\{1,2\}$, and every
candidate contributing to the root convolution selects exactly $\ell$
arm vertices together with the fixed root state $\{s,t\}$. Hence
this shift adds the same constant $\ell+2$ to every candidate value and
does not change the decoding difference $D_i-D_{i-1}$. The lower
bounds are therefore preserved.
\end{proof}

\subsection{Interval structure of feasible cardinalities}
\label{subsec:interval-cardinalities}

We establish an interval property of the feasible count coordinates
of the dynamic program. The argument uses the fact that monophonic
convexity on chordal graphs is a convex geometry
\cite{FarberJamison1986}. In particular, every nonempty convex set
is the convex hull of its extreme vertices. Recall that a vertex
$x$ of a convex set $R$ is extreme if $R\setminus\{x\}$ is
convex. Consequently, if $B\subsetneq R$ are both convex, then
some extreme vertex of $R$ lies outside $B$ and can be deleted
while preserving convexity.

For disconnected chordal graphs, monophonic convexity is
componentwise, so the following arguments apply to each component
separately.

\begin{lemma}[Constrained extreme-vertex deletion]
\label{lem:constrained-extreme-deletion}
Let $H$ be chordal, and let $B\subseteq R\subseteq V(H)$
be monophonically convex. If $B\subsetneq R$, then there exists
$x\in R\setminus B$ such that $R\setminus\{x\}$ is
monophonically convex.
\end{lemma}
\begin{proof}
By the convex-geometry property, $R$ is the convex hull of
its extreme vertices. If every extreme vertex of $R$ belonged
to $B$, then, since $B$ is convex,
\[
R=\operatorname{conv}(\operatorname{ext}(R))
\subseteq B,
\]
contrary to $B\subsetneq R$. Thus some extreme vertex
$x$ belongs to $R\setminus B$, and its deletion preserves
convexity.
\end{proof}

For a node $u$, a fixed boundary selection $X\subseteq K_u$,
and $a\in\{0,1\}$, define the feasible-count support
\[
\mathcal Q_u(X,a)
=
\{q\in\mathbb Z:D_u(X,a,q)>-\infty\}.
\]
Put
\[
q_X=|A\cap X\cap I_u|.
\]

\begin{lemma}[Local interval property]
\label{lem:local-interval-property}
For every node $u$ and every $X\subseteq K_u$, the following
statements hold.
\begin{enumerate}[label=(\roman*)]
\item If $\mathcal Q_u(X,0)$ is nonempty, then
\[
\mathcal Q_u(X,0)
=
[q_X,M_0]\cap\mathbb Z
\]
for some integer $M_0\ge q_X$.
\item If $\mathcal Q_u(X,1)$ is nonempty, then
\[
\mathcal Q_u(X,1)
=
[\ell_1,M_1]\cap\mathbb Z,
\]
where $\ell_1\in\{q_X,q_X+1\}$.
\end{enumerate}
\end{lemma}

\begin{proof}
By the component-neighborhood characterization, a partial
selection feasible at $u$ is precisely a monophonically convex
set of the induced chordal graph $G_u=H[W_u\cup S_u]$.
We use Lemma~\ref{lem:constrained-extreme-deletion}.

First consider an inactive feasible selection $R_u$ with
$R_u\cap K_u=X$. The set $X$ is a clique and hence convex.
If $S_u\setminus X\ne\varnothing$, then
\[
X\cap I_u=\varnothing.
\]
Indeed, any selected $x\in X\cap I_u$ is adjacent to every
vertex of $S_u\setminus X$, all of which lie in the boundary
component. This would give the boundary component a selected
neighbor in $W_u$, contradicting inactivity. Repeatedly delete
extreme vertices from $R_u\setminus X$, retaining $X$, until
only $X$ remains.

The inactive condition is preserved throughout this process.
If $S_u\setminus X$ is empty, there is no boundary component.
Otherwise, deleting a selected vertex $x$ can only enlarge the
boundary component by absorbing $x$. A deleted vertex can join the
boundary component only if it was already adjacent to that component
before deletion. It would then have been a selected neighbor of the
component, contradicting inactivity. Hence no deleted vertex is
absorbed by the boundary component, which acquires no selected
neighbor, so every intermediate set remains inactive. Feasibility
is preserved by the extreme-vertex deletion lemma. The final
count is $q_X$. Each deletion changes the count by zero or one,
so every integer between $q_X$ and the original count is attainable.
This proves (i).

Now consider an active feasible selection $R_u$. Let $C$ be its
boundary component, and choose
\[
z\in R_u\cap W_u
\]
adjacent to $C$. Set $B=X\cup\{z\}$. Since
$S_u\setminus X\subseteq C$ and $S_u$ is a clique, every
vertex of $X$ is adjacent to $C$. The vertex $z$ is also
adjacent to $C$. Thus
\[
B\subseteq N_H(C)\cap(W_u\cup S_u),
\]
which is a clique by local feasibility. Hence $B$ is convex.
Repeatedly delete extreme vertices from $R_u\setminus B$.
The boundary component can only expand, while $z$ remains
selected and its edge to the original boundary component remains.
Thus the same witness $z$ is adjacent to the enlarged component
after every deletion, so activity is preserved. Each intermediate
selection remains monophonically convex by the extreme-vertex
deletion lemma. The component-neighborhood characterization then
guarantees that the exposed neighborhood of the enlarged component
is still a clique.

If $z\in X$, then $B=X$ and the final count in $W_u$ is $q_X$.
If $z\notin X$, then $z\notin K_u$: indeed,
$W_u\cap K_u=I_u$ and every selected vertex of $I_u$ belongs to
$R_u\cap K_u=X$. Thus $z$ lies in the interior of a child subtree.
In this case $B$ contains exactly one additional vertex of $W_u$,
and the final count is
\[
|A\cap B\cap W_u|=q_X+\mathbf 1_{\{z\in A\}}.
\]
For each fixed choice of $z$, every integer between this final
count and the original count is attainable. The possible lower
endpoints are therefore only $q_X$ and $q_X+1$. The union of
the resulting integer intervals is an integer interval, with
lower endpoint in $\{q_X,q_X+1\}$. This proves (ii).
\end{proof}

We next consider the projected child profiles. Fix a node $u$,
a child $c_i$, and a selection $X\subseteq K_u$. Write
\[
Y_i=X\cap S_i.
\]
The separator selection $Y_i$ is fixed in the projection,
but the selection on $I_{c_i}$ is not fixed. We write $E_i^X$ and
$B_i^X$ for the projections of the original tables $D_{c_i}$;
for the boundary-compressed tables $\widehat D_{c_i}$, the corresponding
active projection is denoted by $\operatorname{Act}_i^Y$ (see Section~\ref{subsec:private-compression}).

\begin{lemma}[Projected child supports]
\label{lem:projected-child-intervals}
For every child $c_i$ and fixed $X\subseteq K_u$,
\[
\operatorname{supp}(E_i^X)
=
[0,e_i]\cap\mathbb Z
\]
for some $e_i\ge 0$.
If $B_i^X$ is nonempty, then
\[
\operatorname{supp}(B_i^X)
=
[\beta_i,b_i]\cap\mathbb Z
\]
for some $\beta_i\in\{0,1\}$.
\end{lemma}

\begin{proof}
The inactive projection is nonempty because the selection
$R_{c_i}=Y_i$ is feasible and inactive, with count zero. Indeed,
when $R_{c_i}=Y_i$, every component of $G_{c_i}-Y_i$ has its
neighborhood contained in the clique $Y_i$.

Consider any feasible inactive child selection $R_{c_i}$ with
$R_{c_i}\cap S_i=Y_i$. If $S_i\setminus Y_i\ne\varnothing$,
inactivity forces $R_{c_i}\cap I_{c_i}=\varnothing$, and hence
$R_{c_i}\cap K_{c_i}=Y_i$. The local interval property of
Lemma~\ref{lem:local-interval-property}, applied with $X=Y_i$,
then gives every count between zero and the original count. If
$S_i\setminus Y_i=\varnothing$, then $Y_i=S_i$ and no boundary
component exists. Since $Y_i$ is a clique contained in $R_{c_i}$,
repeated constrained extreme-vertex deletion while retaining $Y_i$
preserves feasibility. Each deletion changes the designated-set count
by zero or one, so every intermediate count down to zero is attainable.
This proves the assertion for $E_i^X$.

Now consider an active child selection. Choose a selected vertex
$z\in W_{c_i}$ adjacent to its boundary component $C$. Activity
implies $S_i\setminus Y_i\ne\varnothing$. Retain only
$Y_i\cup\{z\}$. Every vertex of $Y_i$ is adjacent to
$S_i\setminus Y_i$, since $S_i$ is a clique, and hence is
adjacent to $C$. The vertex $z$ is adjacent to $C$ by choice.
Consequently,
\[
Y_i\cup\{z\}\subseteq
N_H(C)\cap(W_{c_i}\cup S_i),
\]
which is a clique by child feasibility. Repeatedly delete extreme
vertices from the other selected vertices while retaining
$Y_i\cup\{z\}$. Convexity is preserved at each deletion. The boundary component
can only expand, and the retained vertex $z$ remains adjacent to
its original vertices. Hence $z$ continues to witness activity.
The component-neighborhood characterization ensures that the
exposed neighborhood of the expanded component remains a clique. Since $z\notin Y_i$,
the final count in $W_{c_i}$ is exactly
$\mathbf 1_{\{z\in A\}}$. For each fixed $z$, all counts from
this value to the original count are attainable. Taking the union
over all active selections gives an integer interval whose lower
endpoint is zero or one. This proves the assertion for $B_i^X$.
\end{proof}

\begin{theorem}[Interval property of DP feasible cardinalities]
\label{thm:dp-interval-property}
For every node $u$, every boundary selection $X\subseteq K_u$,
and every activity state $a\in\{0,1\}$, the nonempty support
\[
\mathcal Q_u(X,a)
=
\{q:D_u(X,a,q)>-\infty\}
\]
is an integer interval.

Moreover, the global feasible-count support is
\[
\{q:F_{H,A,w}(q)>-\infty\}
=
\{0,1,\ldots,|A|\}
\].
\end{theorem}

\begin{proof}
We proceed from the leaves towards the root. Fix a node $u$
and a selection $X\subseteq K_u$. Let
\[
q_0=|A\cap X\cap I_u|,
\quad
b=b_u(X),
\quad
t=t_u(X).
\]

By Lemma~\ref{lem:projected-child-intervals}, every inactive
child profile has support $[0,e_i]$. Hence the all-inactive
convolution has support
\[
[0,\textstyle\sum_i e_i]\cap\mathbb Z.
\]
After adding the local count $q_0$, its support is an
integer interval starting at $q_0$.

If child $i$ is active, its projected support is an interval
$[\beta_i,b_i]$, with $\beta_i\in\{0,1\}$. Convolving it
with the inactive profiles of the other children gives
an interval starting at $\beta_i$. After adding $q_0$,
the resulting interval starts at $q_0+\beta_i$.

It remains to check which contributions enter each parent
activity state. The all-inactive contribution enters state $bt$,
whereas every active-child contribution enters state $b$. The two
types may enter the same state, so we check their supports together.

If $b=1$ and $t=0$, the all-inactive contribution enters state $0$,
and the active-child contributions enter state $1$. The support of
state $1$ is a union of intervals, each starting at either $q_0$ or
$q_0+1$. Such a union is an integer interval: if an interval starts
at $q_0$, it contains $q_0$ and is adjacent to every interval starting
at $q_0+1$; otherwise all nonempty intervals have the same lower
endpoint $q_0+1$.

In the remaining cases, $bt=b$. Thus the all-inactive and active-child
contributions both enter state $b$. The all-inactive support is an
interval starting at $q_0$. Every active-child support starts at
$q_0$ or $q_0+1$. If an active-child interval starts at $q_0+1$,
it is adjacent to the all-inactive interval, which contains $q_0$;
if it starts at $q_0$, the two intervals overlap. Therefore their
union is an integer interval. The other activity state receives no
contribution. This proves the induction step.

At the root, the global feasible sets are precisely the
monophonically convex subsets of $H$. The empty set and $V(H)$
are both feasible, with designated-set counts $0$ and $|A|$,
respectively. Since monophonic convexity on a chordal graph is
a convex geometry, starting from $V(H)$ we can successively
delete extreme vertices until the empty set is reached. Each
deletion changes $|A\cap R|$ by zero or one. The resulting sequence
therefore attains every integer from $|A|$ down to zero, and no
other count is possible. Hence the global support is exactly
$\{0,1,\ldots,|A|\}$.
\end{proof}

\begin{remark}
The interval property concerns feasibility only. It does
not imply that the optimum values $D_u(X,a,q)$ are concave
or unimodal in $q$, and it does not permit the DP to retain
only the endpoints of a feasible interval. The full
count-indexed weight profiles and the max-plus convolutions
remain necessary.
\end{remark}

\subsection{A complete-graph formula and scalarization limits}
\label{subsec:profile-special-cases}

The profile has a simple closed form on complete graphs. Let $H=K_n$,
let $a_1\ge a_2\ge\cdots\ge a_{|A|}$ be the weights of the
vertices in $A$ in nonincreasing order, and let
$w^+(V(H)\setminus A)=\sum_{v\in V(H)\setminus A}\max\{w(v),0\}$.
Every vertex subset of a complete graph is monophonically convex, so

\begin{proposition}[Complete-graph profile]
For $H=K_n$ and $0\le q\le |A|$,
\[
F_{H,A,w}(q)=\sum_{i=1}^{q}a_i+w^+(V(H)\setminus A).
\]
Consequently, the complete profile can be computed in
$O(n\log n)$ time.
\end{proposition}
\begin{proof}
For a fixed value of $q$, an optimal set contains the $q$ highest-weight
vertices of $A$. Each vertex outside $A$ can be chosen independently,
so it is included exactly when its weight is positive. Sorting the
weights on $A$ and forming prefix sums gives all profile entries.
\end{proof}

A complete profile cannot in general be recovered by optimizing
the linear scalarization $F_{H,A,w}(q)+\lambda q$. The obstruction
already occurs on paths with uniform positive weights.

\begin{proposition}[Scalarization can miss almost all profile entries on equal-weight paths]
\label{prop:equal-weight-path-scalarization}
For every integer $\ell\ge 2$, let $H=P_{\ell+2}$ have path order
$v_0,v_1,\ldots,v_\ell,v_{\ell+1}$, let
$A=\{v_1,\ldots,v_\ell\}$, and assign weight $w(v)=1$ to every vertex.
Then
\[
F_{H,A,w}(q)=
\begin{cases}
q+1,&0\le q\le \ell-1,\\
\ell+2,&q=\ell.
\end{cases}
\]
For every $1\le q\le \ell-1$, the profile entry $F_{H,A,w}(q)$ is
unsupported: it is not optimal for any scalarization parameter
$\lambda\in\mathbb R$. In fact,
\[
G(\lambda):=\max_R\{w(R)+\lambda|A\cap R|\}
=\max\{1,\ \ell+2+\ell\lambda\}.
\]
Thus exactly $\ell-1$ of the $\ell+1$ profile entries are unsupported, and
this fraction tends to one as $\ell$ tends to infinity.
\end{proposition}

\begin{proof}
Every monophonically convex set in a path is an interval (with the
empty set also feasible). If an interval contains exactly $q<\ell$
vertices of $A$, it cannot contain both $v_0$ and $v_{\ell+1}$, since
then it would contain all of $A$. Its intersection with $A$ is
therefore an interval of $q$ vertices, and it contains at most one
additional endpoint outside $A$. Hence its cardinality is at most
$q+1$. This bound is attained by taking $q$ consecutive vertices
of $A$ together with an adjacent endpoint; for $q=0$, take either
endpoint alone. If $q=\ell$, an interval containing all of $A$ can
be extended to both ends, and the full path is optimal. This proves
the stated profile.

For $1\le q\le \ell-1$, the line segment joining the endpoint profile
points $(0,1)$ and $(\ell,\ell+2)$ has height
\[
\left(1-\frac q\ell\right)F_{H,A,w}(0)
+\frac q\ell F_{H,A,w}(\ell)
=q+1+\frac q\ell,
\]
which is strictly greater than $F_{H,A,w}(q)=q+1$. Adding the linear
term $\lambda q$ preserves this strict inequality, so no interior
cardinality can maximize the scalarized objective. The two endpoint
values give
\[
G(\lambda)=\max\{F_{H,A,w}(0),F_{H,A,w}(\ell)+\ell\lambda\}
=\max\{1,\ell+2+\ell\lambda\},
\]
as claimed.
\end{proof}

For instance, on the three-vertex path with centre $x$ and leaves
$y,z$, take $A=\{x,y\}$ and weights $w(x)=2$, $w(y)=5$, and
$w(z)=4$. Direct enumeration gives
$(F(0),F(1),F(2))=(4,6,11)$, and
$G(\lambda)=\max\{4,6+\lambda,11+2\lambda\}$; the middle entry is
never optimal. Proposition~\ref{prop:equal-weight-path-scalarization}
gives the stronger asymptotic statement. This explains why parametric
scalar optimization,
including the related parametric-closure viewpoint~\cite{Eppstein2018},
cannot replace direct computation of the entire profile.

\section{Experimental evaluation}
\label{sec:experiments}

An independent brute-force oracle checks candidate subsets against the
defining induced-path condition and computes the complete count-indexed
profile. The resulting 10,828 comparisons validate the uncompressed
clique-tree dynamic program. The boundary-compressed recurrence is tested
separately using the state-level verifier and the profile comparisons
reported below.
The exhaustive test enumerated all 1,099 labeled graphs on one through
five vertices, of which 894 were chordal. Each chordal graph
was tested with four designated-set choices (the empty set, the full
vertex set, and the even- and odd-indexed vertices) and three integer
weight assignments: constant one, the indicator of the even-indexed
vertices, and the alternating assignment that is $1$ on odd-indexed
vertices and $-1$ on even-indexed vertices. Thus each chordal graph
contributed 12 comparisons. Coincident configurations at $n=1$ were
still run separately. Table~\ref{tab:oracle-exhaustive-counts} lists the order-by-order counts.

A further 100 random chordal graphs were tested using the single seed
$20261128$. Their orders were sampled uniformly from $\{6,7,8\}$; each
new vertex was joined to a random subset of a uniformly selected existing
maximal clique, with each clique vertex included independently with
probability $0.55$. For each graph, the designated set was sampled by
independent vertex inclusion with probability $0.5$, and weights were
sampled independently and uniformly from $\{-2,-1,0,1,2,3\}$.
For each trial, the same pseudorandom stream is consumed in this order:
first the graph order is sampled, then the graph is generated, then the
designated set is sampled, and finally the vertex weights are assigned.
The 100 random tests contributed one comparison each. Together with the
10,728 exhaustive comparisons, they give 10,828 comparisons in total, and
every computed profile agreed exactly with the oracle.
The seed and aggregate counts are recorded with the experimental data.
the shared software and hardware environment is specified in the
Experimental environment paragraph at the end of this section.
Exact rational-weight comparisons using \texttt{Fraction}-valued inputs
were also performed after integer coercions were removed from both the
implementation and the oracle. These tests passed on path, star, complete,
and disconnected chordal graphs and are not included in the 10,828
comparisons.
The proof establishes correctness for chordal graphs, while the oracle
checks independently validate the implementation.

\begin{table}[t]
\centering
\caption{Exhaustive DP--oracle comparisons by graph order. Every chordal
graph was tested with four designated-set choices and three integer
weight assignments, giving 12 comparisons per graph.}
\label{tab:oracle-exhaustive-counts}
\small
\begin{tabular}{r r r r}
\toprule
$n$ & Labeled graphs & Chordal graphs & Comparisons \\
\midrule
1 & 1 & 1 & 12 \\
2 & 2 & 2 & 24 \\
3 & 8 & 8 & 96 \\
4 & 64 & 61 & 732 \\
5 & 1,024 & 822 & 9,864 \\
\midrule
Total & 1,099 & 894 & 10,728 \\
\bottomrule
\end{tabular}
\end{table}

An initial uninstrumented sweep covered 36 $k$-tree instances with
$n\in\{20,40,60\}$, clique number $\omega\in\{3,4,5,6\}$, and
path-like, star-like, and balanced clique trees. All 36 cases completed.
runtimes ranged from 0.0044 to 0.0637 seconds and the largest traced
Python allocation peak was 1.60 MB. The next size sweep covered
$n\in\{20,40,60,80,120,200,300,500\}$, retaining the same four
clique numbers and three tree shapes, for 96 cases. All 96 completed. The instrumented runtime and peak traced Python memory at
$n=500$ are reported in \Cref{tab:clique-tree-convex-dp-scale}; these
measurements include instrumentation overhead and should not be compared
directly with the uninstrumented pilot.

Across the expanded sweep, the path-like clique trees generated
more states than the star-like and balanced trees at the same
$n$ and $\omega$. At $n=500$, the path-like cases used between 248,810 and
448,911 states, compared with 4,465--32,179 for star-like trees and
10,342--53,016 for balanced trees. Thus, graph order and maximum
clique size alone do not determine the observed state-space size.
clique-tree shape is also an important factor. The largest observed run took
1.6728 seconds and used 86.16 MB of traced Python memory.

The instrumentation records all four convolution sites. At
$n=500$, the number of calls for each of the three shapes is 10,934,
22,816, 46,530, and 93,860 at clique numbers $3,4,5,6$, respectively.
The pair-attempt counts are reported per instance in
Table~\ref{tab:clique-tree-convex-dp-scale}. Instrumented and
uninstrumented outputs agree in all 96 cases. The finite oracle comparisons
provide the independent small-instance correctness check. The large
scaling cases measure performance and instrumentation transparency.

\subsection{Additional exactness, baseline, and scalability experiments}
\label{subsec:additional-experiments}

The implementation was also tested with exact rational weights. We
enumerated all labeled chordal graphs on one through four vertices, every
choice of the designated set $A$, and two families of rational weight
assignments. The dynamic-programming profile was compared entry by entry
with the independent subset-enumeration oracle in 2,100 comparisons. All
comparisons passed. Since the implementation uses the supplied numeric
values without integer coercion, these tests confirm exact handling of
\texttt{Fraction}-valued weights on the tested instances.

A further comparison matched the dynamic program against the exhaustive
oracle on the same objective and complete count-indexed output. The oracle
enumerates every vertex subset, tests monophonic convexity directly, and
retains the maximum weight separately for each value of $|A\cap R|$.
Thus this is a like-for-like comparison of the entire profile, rather than
of the profile against a single unconstrained optimum. We used three
clique-tree shapes and nine instances with $n\in\{9,13,17\}$. Every
profile agreed exactly. Table~\ref{tab:baseline-profile} reports the
measured times and speedups. The exhaustive baseline becomes expensive
quickly: at $n=17$ it required approximately one minute per instance,
whereas the dynamic program completed in under one millisecond.

\begin{table}[t]
\centering
\caption{Exact profile comparison with exhaustive subset enumeration.}
\label{tab:baseline-profile}
\small
\begin{tabular}{llrrrr}
\toprule
Shape & $n$ & DP (s) & Exhaustive (s) & Speedup & Agreement\\
\midrule
Path-like & 9  & 0.00045 & 0.08419 & 188.47$\times$ & Yes\\
Star-like & 9  & 0.00044 & 0.08695 & 199.38$\times$ & Yes\\
Balanced  & 9  & 0.00038 & 0.08778 & 229.29$\times$ & Yes\\
Path-like & 13 & 0.00065 & 2.85602 & 4,410.40$\times$ & Yes\\
Star-like & 13 & 0.00064 & 2.73893 & 4,272.57$\times$ & Yes\\
Balanced  & 13 & 0.00059 & 2.76516 & 4,650.90$\times$ & Yes\\
Path-like & 17 & 0.00092 & 66.29775 & 72,029.73$\times$ & Yes\\
Star-like & 17 & 0.00085 & 61.52343 & 72,331.06$\times$ & Yes\\
Balanced  & 17 & 0.00089 & 62.65258 & 70,561.70$\times$ & Yes\\
\bottomrule
\end{tabular}
\end{table}

A separate structural sweep tested 45 instances: path-like, star-like,
and balanced clique trees, with $\omega\in\{3,4,5,6,7\}$ and
$m\in\{30,60,90\}$. Each generated graph was checked for chordality,
and the clique tree reconstructed by the implementation was verified to
be isomorphic to the prescribed tree. All 45 runs completed and returned
the full feasible count support $\{0,\ldots,|A|\}$. At $m=90$, the
observed running times ranged from 0.0211 to 0.5636 seconds for path-like
trees, 0.0251 to 0.3182 seconds for star-like trees, and 0.0232 to
0.3053 seconds for balanced trees. For example, at $\omega=7$ and
$m=90$, the state counts were 778,279, 130,909, and 88,019,
respectively.

A larger sweep covered $m\in\{120,180,240,360\}$ maximal cliques
and $\omega\in\{3,5,7\}$ for all three shapes, giving 36 further
instances. In each case, the reconstructed clique tree matched the
prescribed tree and the complete feasible count support was present. The graphs in this construction have
\[
 n=\omega+(m-1)(\omega-1)
\]
vertices. Table~\ref{tab:large-scalability} gives the results at the largest
value $m=360$. At $\omega=7$, this corresponds to $n=2161$ vertices.

\begin{table}[t]
\centering
\caption{Uninstrumented DP scalability results at $m=360$.}
\label{tab:large-scalability}
\small
\begin{tabular}{r l r r r r}
\toprule
$\omega$ & Shape & $n$ & Diameter & Time (s) & States\\
\midrule
3 & Path-like & 721 & 359 & 0.4248 & 327,233\\
3 & Star-like & 721 & 240 & 0.3276 & 111,593\\
3 & Balanced  & 721 & 15  & 0.2898 & 13,877\\
5 & Path-like & 1,441 & 359 & 2.0649 & 2,199,826\\
5 & Star-like & 1,441 & 144 & 1.2411 & 456,208\\
5 & Balanced  & 1,441 & 15  & 1.1025 & 90,459\\
7 & Path-like & 2,161 & 359 & 9.6687 & 12,589,159\\
7 & Star-like & 2,161 & 104 & 4.6697 & 1,877,407\\
7 & Balanced  & 2,161 & 15  & 4.1688 & 507,109\\
\bottomrule
\end{tabular}
\end{table}

For fixed $\omega=7$, increasing $m$ from 120 to 360 multiplies the
running time by factors of 10.04, 8.51, and 8.17 for path-like,
star-like, and balanced trees, respectively. The corresponding state
counts increase by factors of 9.07, 8.36, and 3.85. At $m=360$ and
$\omega=7$, the path-like instance generates about 24.8 times as many
states as the balanced instance.

An earlier clique-chain sweep covered 15 instances with
$\omega\in\{3,4,5,6,7\}$ and $n\in\{30,60,90\}$. All runs passed
the full-support check. Across these instances, the measured runtime
ranged from 0.0040 to 0.0727 seconds. This experiment extends the evaluation to a path-shaped family
with a different size range and objective construction.

These experiments use deterministic graph and weight constructions.
Their uninstrumented wall-clock times are reported separately from the
instrumented $n=500$ results in
Table~\ref{tab:clique-tree-convex-dp-scale}.

\subsection{Sequential child aggregation: exactness and runtime}
\label{subsec:sequential-aggregation-experiments}

A separate experiment compared prefix--suffix child aggregation in the
uncompressed clique-tree dynamic program with the sequential $Z/O$
recurrence of Lemma~\ref{lem:sequential-child-aggregation}. On 900 randomly generated
chordal graphs, the sequential implementation's optimum values agreed
with brute force, and the complete profiles produced by the two
implementations agreed entry by entry. A separate comparison
on the 96-case scalability family
($\omega\in\{3,4,5,6\}$, $n\in\{20,40,60,80,120,200,300,500\}$,
and path-like, star-like, and balanced clique trees) also found exact
profile equality in every case.

For a repeated paired benchmark, each of the 96 instances was run five
times with each implementation, alternating execution order within each
repetition. Thus the benchmark comprises 960 measured DP runs. The
complete profiles agreed in every paired repetition (480 paired
profile comparisons). For each instance, the median of its five runs was
used to compare the implementations. The sequential version was faster
on 91 instances and slower on five. The median and mean ratios of
sequential to prefix--suffix runtime were 0.9336 and 0.9334,
respectively, corresponding to a median runtime reduction of about
6.6\%. The median peak-memory ratio was 1.0, so the change did not
produce a measurable systematic memory reduction. The largest observed
slowdown among the five slower cases was small (the largest ratio was
1.0184).

This paired benchmark isolates child aggregation in the uncompressed
clique-tree dynamic program. The boundary-compressed formulation uses
the same sequential recurrence, which reduces the number of convolution
stages and improves runtime on this test family without changing the
asymptotic bounds of $O(2^\beta n^3)$ time and $O(2^\beta n^2)$ space.

\subsection{Validation and controlled experiments for private-vertex compression}
\label{subsec:compression-experiments}

The boundary-compressed recurrence was implemented independently of
the uncompressed dynamic-programming tables, and its complete profile was
compared with the uncompressed implementation.
Ninety randomly generated chordal-graph instances passed exact
entry-by-entry profile comparison. We also used an independent
state-level verifier that does not call either DP implementation: it
enumerates feasible partial selections for the original state, aggregates
them over private-vertex choices, and compares the resulting tables with
the compressed recurrence at every clique-tree node. This verifier
passed 224 graph/weight instances, covering 692 clique-tree nodes.
331 nodes had nonempty $J_u$, 558 had nonempty $P_u$, and the largest
boundary signature encountered had size four. Both integer and exact
rational weights were included.

Two further exhaustive checks examined this state identity on all
connected labelled chordal graphs with at most five vertices. In
both checks, all partial selections and private subsets were enumerated.
for each graph and designated-set choice, up to four deterministic
signed-integer weight vectors were tested. For graphs on at most four
vertices, every subset $A$ was considered, while six representative
choices of $A$ were used at order five. The first check used one
maximum-weight clique tree and one fixed rooting for each graph. It
covered 15,374 weighted instances and compared 263,381 state keys, with
no discrepancies.

The second check removed the dependence on that particular decomposition.
For each graph, we enumerated every maximum-weight spanning tree of its
maximal-clique intersection graph, hence every clique tree represented by
that construction, and then considered every possible root of each tree.
This produced 925 clique trees and 2,989 rooted clique-tree instances
across the 582 connected labelled chordal graphs. The resulting 76,126
weighted instances involved 1,332,933 state-key comparisons, all of
which agreed. The order-five tests use six designated-set masks rather
than all subsets.

To assess the effect of a boundary substantially smaller than a clique,
we constructed 144 chordal instances with exact clique numbers
$\omega\in\{8,10,12\}$, boundary caps in $\{2,3,4,5\}$, and 20, 40,
or 80 maximal cliques. The clique-tree shapes included path-like,
star-like, balanced, and mixed structures, with cyclic and random
separator choices. Every instance respected its prescribed boundary
cap, and the observed ratios $\beta/\omega$ ranged from 0.167 to 0.625.
All 144 complete profiles agreed between the uncompressed and
boundary-compressed implementations. The median uncompressed-to-compressed
runtime ratio was $11.270\times$, with a range from $2.711\times$ to
$72.587\times$. For example, at
$(\omega,\beta_{\rm cap},m)=(12,2,80)$, the uncompressed implementation
took 56.1850 seconds and the boundary-compressed implementation took
0.7740 seconds, a $72.59\times$ speedup on this controlled family.

A fixed-order experiment examined the effect of increasing the boundary
parameter while holding the graph order at $n=200$. For each
$\beta\in\{6,8,10,12\}$, we generated path-like, star-like, and
balanced clique-tree instances whose reconstructed boundary parameter
matched the target value. The graph, designated set, and signed-integer
weights were generated deterministically for each parameter--shape pair.
Each run was executed in a separate process with a 900-second timeout and
an 8-GiB address-space limit. Table~\ref{tab:high-beta-pressure} reports
the number of created states, wall-clock runtime, peak resident set size
(RSS), and peak Python allocation measured by \texttt{tracemalloc}.

Averaged over the three shapes, the number of states increased from
39,459 at $\beta=6$ to 1,093,178 at $\beta=12$, while mean runtime
increased from 0.383 to 13.788 seconds and mean peak RSS from 56.34 to
416.50 MiB. Thus, over this tested range, the mean state count and runtime
increased by factors of approximately 27.7 and 36.0, respectively. The
path-like instances generated the most states at every tested value of
$\beta$, although peak RSS did not always follow the state-count order;
for example, at $\beta=10$ the star-like instance had the largest peak
RSS. The number of convolution calls was the same across the three shapes
at each fixed $\beta$, and increased from 36,860 at $\beta=6$ to
2,309,768 at $\beta=12$.

All 12 instances completed. There were no timeouts, address-space-limit
failures, runtime errors, or mismatches between the target and reconstructed
boundary parameters. The longest run took 14.419 seconds, and the largest
sampled peak RSS was 455.24 MiB, both well within the imposed limits. The
8-GiB restriction is an address-space limit rather than an RSS cap, and
process-level sampling may not capture very brief RSS peaks.

An extended pressure-test sweep covered graph orders
$n\in\{200,300,500\}$ and boundary sizes up to $\beta=14$. The additional instances use the
same three clique-tree shapes and deterministic construction, with a
900-second timeout for $\beta\leq 12$ and a 1,800-second timeout for
$\beta=14$, under the same 8-GiB address-space limit. The extended dataset comprises 39 distinct
$(n,\beta,\text{shape})$ configurations in total, including the 12
fixed-order instances summarized in Table~\ref{tab:high-beta-pressure};
the 27 additional runs extend the
coverage to $n=300,500$ and $\beta=14$. All 39 instances completed
successfully. The instances were generated with base seed
$20261130$. For a target pair $(n,\beta)$ and a tree shape $s$, the
instance seed was
\[
20261130+1009\beta+9176n+\operatorname{index}(s),
\]
where the shape order is path-like, star-like, and balanced. The archived
runs sampled process RSS every $0.05$ seconds and imposed an 8-GiB
address-space limit. The per-case timeout was 900 seconds for $\beta\leq12$ and 1,800 seconds for
$\beta=14$. States is the cumulative number of newly created DP state keys. Calls
counts the max-plus convolution calls, and Pair attempts counts the
input-entry pairs examined by those convolutions. Peak RSS is sampled at the process
level; Python peak is measured separately by \texttt{tracemalloc}.
The machine-readable archives for the 39-configuration sweep do not
repeat the hardware fields. The common experimental environment is
specified at the end of this subsection.
Table~\ref{tab:high-beta-scaling} reports means over the three shapes for
each $(n,\beta)$ pair. Peak RSS is the sampled process-level measurement,
whereas Python peak is the maximum allocation tracked by
\texttt{tracemalloc}.

The effect of increasing $\beta$ is consistent across the three graph
orders. Raising $\beta$ from 12 to 14 increases the mean number of states
by factors between 3.72 and 3.89, and the mean runtime by factors between
3.87 and 3.93. The corresponding number of convolution calls increases
by approximately a factor of four. At fixed $\beta=14$, increasing $n$
from 200 to 500 raises the mean state count from 4.25 million to 11.03
million and the mean runtime from 54.14 to 144.88 seconds.

Clique-tree shape also has a consistent effect on the state count:
path-like trees generate more states than balanced trees, which in turn
generate more than star-like trees, in all 13 tested $(n,\beta)$
configurations. Peak RSS does not always follow this ordering, as it also
depends on the intermediate data structures retained during the
computation. The largest instance, with $n=500$ and $\beta=14$, generated
14,100,991 states on a path-like clique tree and ran in 154.97 seconds;
its sampled peak RSS was 4,267.68 MiB and its Python allocation peak was
1,940.54 MiB. The 27 additional configurations also completed without
timeouts, runtime errors, or address-space-limit failures, and their reconstructed
boundary parameters matched the targets.

Beyond the $\beta=14$ sweep, an additional test considered a
high-degree star-like instance. The instance has $n=300$, $\beta=16$, 285 maximal
cliques, and maximum clique-tree degree 186. The earlier implementation did not complete: it terminated with a
\texttt{MemoryError}, with sampled RSS reaching 8,132.09 MiB under the
8-GiB address-space limit. We then replaced the two per-key score dictionaries in each
projected child-index entry by an inline singleton representation,
allocating an overflow dictionary only when a score profile contains
multiple count values. This changes only the storage representation:
the DP state, transitions, and max-plus recurrence are unchanged, and
all count values remain represented. With this representation, the
same deterministic benchmark completed with 19,137,192 states in
351.00 seconds. Its sampled peak RSS was 6,477.44 MiB and its
\texttt{tracemalloc} peak was 2,324.84 MiB.

A complementary memory-lifetime change releases each child's original
DP table once its projected index has been constructed. On the fixed-order
$n=200$ family, all six instances with $\beta\in\{16,17\}$ and the three
clique-tree shapes completed. Runtimes ranged from 191.55 to 408.21
seconds, while sampled peak RSS ranged from 183 to 7,834 MiB. At
$n=300$ and $\beta=16$, the path-like and balanced instances also
completed, in 334.44 and 293.95 seconds, with peak RSS of 179.5 and
1,839.4 MiB, respectively. The corresponding star-like instance still
exceeded the memory limit (8,149.2 MiB). The per-shape outcomes are
summarized in Table~\ref{tab:targeted-high-beta-n300}. Thus, releasing
obsolete child tables substantially reduces memory on some tree shapes,
but does not remove the high-degree star bottleneck. The compact score
representation described in Appendix~\ref{app:compact-score-records}
is what allows that instance to complete. These runs extend the observed
range to $\beta=17$ at $n=200$.

A separate rerun at fixed order $n=200$ covered
$\beta\in\{15,16,17\}$ and all three clique-tree shapes. The rerun used seed 20261130, a per-instance timeout of 1,800 s,
an 8-GiB address-space limit imposed on each worker, and RSS sampling
at 0.05-s intervals. All nine instances completed, and the reconstructed
boundary parameter equalled its target in every case. The numbers of
maximal cliques were 186, 185, and 184 for $\beta=15,16,17$,
respectively. The archived experimental records agree on every reported field.

The rerun extends the documented $n=200$ range to $\beta=15$ and
provides per-shape measurements for all three values of $\beta$.
Table~\ref{tab:targeted-high-beta-rerun} reports the per-shape runtime,
memory, and state counts, and Table~\ref{tab:targeted-high-beta-convolutions}
reports the corresponding convolution statistics. Runtime ranges from
116.08 to 505.02 s. The sampled peak RSS ranges from
97.25 MiB on the path-like $\beta=15$ instance to 7,302.62 MiB on the
star-like $\beta=17$ instance. At each fixed $\beta$, the star-like
instance has the largest memory footprint, the balanced instance is
intermediate, and the path-like instance is smallest. At
$n=200,\beta=17$, the star-like sampled peak RSS is approximately 26.6
times the path-like value. The number of convolution calls depends on $\beta$ and is the same
across the three shapes in this family, whereas pair attempts and output
entries vary with the shape.

The inline singleton and overflow-dictionary representation is
specified in Appendix~\ref{app:compact-score-records}.

\paragraph{Experimental environment.}
All experiments were conducted in a Linux environment running under
Windows Subsystem for Linux 2 (WSL2), on a machine equipped with an
Intel Core i9-13900K processor (16 physical cores and 32 logical
processors) and 32 GiB of memory. The software environment consisted of
Python 3.10.12 and NetworkX 3.4.2. Each high-$\beta$ rerun instance was
executed in an isolated subprocess with an 8-GiB address-space limit
imposed through \texttt{RLIMIT\_AS}. Peak resident memory usage was
sampled at 0.05-s intervals.

\subsection{Implementation-level comparison on generated low-clique chordal graphs}
\label{subsec:cdm-comparison}

The dynamic program was compared with an implementation of the CDM
algorithm~\cite{CardinalDoignonMerckx2019}. The algorithm works with
an extended graph in which each maximal clique has a private
zero-weight dummy vertex (adding one when necessary) and associates a
rooted poset with each possible root clique. Their Theorems 4 and 5 establish the rooted-poset structure
and the correspondence between ideals and rooted convex sets when no
blocking arcs are present. Theorem 6 justifies the weight-preserving
contraction used for general instances. The algorithm combines Picard's
maximum-closure procedure with recursively computed separator labels.
The baseline uses an independent Python implementation of the published
procedure, with cached clique--separator structures, rooted-poset
relations, and arc labels. Each maximum-weight ideal subproblem is solved by a NetworkX
minimum-cut call using the \texttt{preflow\_push} flow routine. The implementation and driver are included in the experimental source
bundle. They are not an author-supplied executable. The published structural
results are used without reproducing their proofs.

Because the CDM algorithm returns an unconstrained maximum-weight
solution while our dynamic program computes the full count-indexed profile,
we compare the CDM optimum with $\max_q F_{H,A,w}(q)$ for each graph and
weight function. The instances are generated under the stated small-clique-size
constraints and do not represent all chordal graphs.

The test set contains 54 connected chordal graphs with
$n\in\{20,30,40,60,80,100\}$. For each pair consisting of a vertex
count $n$ and a requested clique-size upper bound in $\{3,5,7\}$,
we used three pseudorandom seeds. The seeds were
$\{20261130,20261131,20261132\}$ for $n\in\{20,30,40\}$ and
$\{20261201,20261202,20261203\}$ for
$n\in\{60,80,100\}$. Each graph was generated by repeated
simplicial-vertex addition. At each step, the generator selects an
existing maximal clique uniformly from its current list and adds a
simplicial vertex adjacent to a subset of that clique. The subset size is
chosen uniformly from the eligible sizes $1,\ldots,\min\{|K|,\omega_0-1\}$,
where $\omega_0$ is the requested clique-size upper bound, and the subset
is then chosen uniformly among subsets of that size.
Vertex weights are sampled independently and uniformly from the
integers in $[-5,10]$; each vertex is independently included in the
designated set with probability $0.5$. The same pseudorandom stream
is consumed sequentially: first for graph generation, then for weight
assignment, and finally for designated-set sampling. This procedure defines the test distribution. The reported $\omega$ is
the actual maximum clique size of
each generated graph, which can be smaller than its requested upper
bound.

All 54 instances passed three checks: equality of the CDM and DP scalar
optima, equality between the returned CDM set's weight and its reported
objective, and independent verification of monophonic convexity using the
component-neighborhood characterization in
\Cref{thm:monophonic-component-neighborhood}. Every instance also executed at least one blocking-arc contraction,
so this comparison exercises the general contraction branch rather than
only the no-blocking-arcs special case. We report the CDM-to-DP runtime
ratio
$R=t_{\mathrm{CDM}}/t_{\mathrm{DP}}$, which ranged from
$12.04$ to $304.44$, with a median of $57.72$. Thus, CDM took between
$12.04$ and $304.44$ times as long as the DP on this test family;
equivalently, the DP was faster by these factors. The measured runtimes ranged from approximately $0.027$ to $7.17$
seconds for CDM and from $0.0017$ to $0.0377$ seconds for the DP. The
ratios characterize these implementations on the stated instances, not
the algorithms' published worst-case running times. The per-instance archive records graph-generation seeds,
timings, contraction counts, and verification outcomes; the Python
version and hardware configuration are the same as those specified in
the Experimental environment paragraph.

A structured six-instance family obtained by extending the graph in
Figure~8 of the CDM paper provides an additional test. These instances were designed so
that the general CDM solver performs blocking-arc contractions. In
addition to comparing CDM with the DP, we exhaustively enumerated all
vertex subsets and independently tested monophonic convexity. All three
methods returned the same optimum on every instance. The original Figure~8
instance was also reconstructed end to end: CDM returned the set
$\{1,2,6\}$ of weight 5, with five contractions and 13 Picard calls, and
the DP profile had maximum value 5. The six structured instances and
their contraction statistics are summarized in
Table~\ref{tab:cdm-contraction-tests}.

Together, the random and structured instances test scalar-optimum
agreement and runtime on generated graphs, with the structured cases
also providing exhaustive subset verification for instances involving
blocking-arc contractions.

The compressed recurrence admits the boundary-parameter bound stated
in Theorem~\ref{thm:boundary-complexity}. In particular, its exponential
factor is governed by $\beta=\max_u|B_u|$, rather than directly by the
maximum clique size $\omega$. Since $B_u\subseteq K_u$, we have
$\beta\le\omega$, and the improvement can be substantial when most
vertices of each clique are private to that clique-tree node. The
controlled-beta experiments reported earlier illustrate this regime.

\section{Discussion}
\subsection{Relation to the CDM framework}

CDM uses rooted-poset ideals and blocking-arc contractions to optimize a
scalar unconstrained objective. The present dynamic program computes the
complete count-indexed profile. Its boundary signature and activity flag
record the information needed to combine a subtree with its parent, and
the unique-active-child property supports sequential $Z/O$ aggregation
of the all-inactive and exactly-one-active cases. The two methods
therefore differ in both representation and output: CDM returns an
unconstrained optimum, whereas our dynamic program retains
the optimum at every feasible count.

The rooted-poset representation also raises a separate structural
question. The no-blocking-arcs condition does not bound the treewidth of
its Hasse graph. Appendix~\ref{app:cdm-hasse-treewidth} shows that this
remains true for height-three constructions and establishes a more
general minor-universality result. Thus, the absence of blocking arcs
alone does not yield a bounded-treewidth guarantee for that
representation.

\subsection{Boundary parameter and computational implications}

The running-time upper bound is exponential in the maximum boundary size
$\beta$. The state-distinguishability and communication lower bounds
show that exact boundary representation and child-profile aggregation
can still require substantial information when $\beta=2$. They do not,
however, settle the complexity of the problem under a bounded-$\beta$
restriction, which remains open.

The experiments illustrate how this parameter interacts with graph
structure. Controlled-$\beta$ tests quantify the effect of boundary
compression, while the scalability studies show that clique-tree shape
also influences state counts, runtime, and memory use at a fixed
parameter value. The high-$\beta$ evaluation records both successful
runs and resource-limit failures, complementing the worst-case bound
with implementation-level behavior. Per-instance measurements are
provided in Appendix~\ref{app:extended-experimental-tables}.

\section{Conclusion}
We developed an exact clique-tree dynamic program for computing the
complete count-indexed maximum-weight monophonic-convex set profile on
chordal graphs. By compressing private vertices into count-indexed profiles, the
algorithm retains only a boundary signature in each state and runs
in $O(2^\beta n^3)$ time and $O(2^\beta n^2)$ space. The parameter $\beta$ is independent of the choice and rooting of the
clique tree and equals the clique number of the subgraph induced by the
non-simplicial vertices.

The structural results establish correctness, give a worst-case bound
of $2^\beta(s+1)$ externally distinguishable state classes, and prove
linear one-way communication lower bounds for exact child-profile
aggregation on paths with $\beta=2$, covering distributed nonnegative
weights, binary weights, positive weights in $\{1,2\}$, and distributed
designated-set membership under unit weights. They also establish
NP-completeness and W[1]-hardness of the fixed-cardinality decision
problem on split graphs and show that scalarization can omit an
arbitrarily large fraction of the profile coordinates. Independent state-level
verification, exhaustive profile comparisons, exact rational-weight
tests, and controlled experiments support the implementation. The
systematic high-$\beta$ sweep covers 39 configurations up to $n=500$.
additional runs reach $\beta=17$ at $n=200$ and $\beta=16$ at $n=300$
with the compact-score representation.

\appendix
\section{Extended experimental tables}
\label{app:extended-experimental-tables}

Tables~\ref{tab:high-beta-pressure}--\ref{tab:high-beta-scaling}
collect the high-$\beta$ pressure tests, the $n=200$ rerun and convolution
statistics, the $n=300$ storage comparison, the instrumented $n=500$
results, and the extended scaling sweep. Table~\ref{tab:cdm-contraction-tests}
reports the structured CDM contraction tests.

\begin{table}[t]
\centering
\caption{High-$\beta$ pressure tests at fixed order $n=200$. Peak RSS is
sampled at the process level; peak Python allocation is measured by
\texttt{tracemalloc}.}
\label{tab:high-beta-pressure}
\small
\begin{tabular}{r l r r r r}
\toprule
$\beta$ & Shape & States & Runtime (s) & Peak RSS (MiB) & Python peak (MiB) \\
\midrule
6  & Path-like & 84,402    & 0.455  & 57.88  & 10.54 \\
6  & Star-like & 13,323    & 0.353  & 56.22  & 9.36 \\
6  & Balanced  & 20,651    & 0.341  & 54.91  & 8.97 \\
8  & Path-like & 162,059   & 1.158  & 72.44  & 18.33 \\
8  & Star-like & 50,612    & 0.976  & 68.54  & 16.68 \\
8  & Balanced  & 72,674    & 1.041  & 59.01  & 10.28 \\
10 & Path-like & 421,170   & 3.930  & 154.34 & 48.67 \\
10 & Star-like & 199,584   & 3.536  & 189.75 & 69.38 \\
10 & Balanced  & 280,124   & 3.587  & 113.21 & 34.84 \\
12 & Path-like & 1,375,740 & 14.419 & 455.24 & 168.89 \\
12 & Star-like & 817,736   & 13.091 & 446.39 & 165.50 \\
12 & Balanced  & 1,086,059 & 13.856 & 347.88 & 135.11 \\
\bottomrule
\end{tabular}
\end{table}

\begin{table}[t]
\centering
\caption{Per-shape results of the deterministic $n=200$ high-$\beta$
rerun. RSS is the sampled peak resident memory; traced memory is the
peak reported by \texttt{tracemalloc}.}
\label{tab:targeted-high-beta-rerun}
\scriptsize
\begin{tabular}{r l r r r r r r}
\toprule
$\beta$ & Shape & Diameter & Max degree & Runtime (s) & Peak RSS (MiB)
& Traced (MiB) & States \\
\midrule
15 & Path-like & 185 & 2  & 128.85 & 97.25    & 26.42    & 10,374,119 \\
15 & Star-like & 4   & 39 & 116.08 & 1,839.90 & 699.16   & 6,554,125 \\
15 & Balanced  & 15  & 4  & 124.38 & 664.03   & 268.12   & 8,657,728 \\
16 & Path-like & 184 & 2  & 259.53 & 163.14   & 53.33    & 20,201,498 \\
16 & Star-like & 4   & 37 & 231.22 & 3,634.50 & 1,395.81 & 13,140,509 \\
16 & Balanced  & 15  & 4  & 243.98 & 1,270.22 & 520.83   & 16,779,007 \\
17 & Path-like & 183 & 2  & 505.02 & 274.69   & 90.74    & 40,092,648 \\
17 & Star-like & 4   & 67 & 460.63 & 7,302.62 & 2,821.77 & 25,887,244 \\
17 & Balanced  & 15  & 4  & 486.84 & 2,504.34 & 1,045.48 & 33,544,658 \\
\bottomrule
\end{tabular}
\end{table}

\begin{table}[t]
\centering
\caption{Convolution statistics for the $n=200$ high-$\beta$ rerun.
Calls is the number of max-plus convolution calls; Pair attempts is the
number of input-entry pairs examined; Output entries counts retained
convolution output entries.}
\label{tab:targeted-high-beta-convolutions}
\scriptsize
\begin{tabular}{r l r r r}
\toprule
$\beta$ & Shape & Convolution calls & Pair attempts & Output entries \\
\midrule
15 & Path-like & 18,186,240 & 20,427,572 & 20,425,952 \\
15 & Star-like & 18,186,240 & 18,423,306 & 18,411,905 \\
15 & Balanced  & 18,186,240 & 19,552,014 & 19,540,332 \\
16 & Path-like & 36,175,872 & 40,243,917 & 40,243,037 \\
16 & Star-like & 36,175,872 & 36,692,341 & 36,679,641 \\
16 & Balanced  & 36,175,872 & 38,457,258 & 38,448,472 \\
17 & Path-like & 71,958,528 & 79,943,115 & 79,941,925 \\
17 & Star-like & 71,958,528 & 72,839,549 & 72,827,590 \\
17 & Balanced  & 71,958,528 & 76,846,049 & 76,835,189 \\
\bottomrule
\end{tabular}
\end{table}

\begin{table}[t]
\centering
\caption{Earlier targeted $n=300$, $\beta=16$ runs using two storage
representations.}
\label{tab:targeted-high-beta-n300}
\small
\begin{tabularx}{\textwidth}{>{\raggedright\arraybackslash}X >{\raggedright\arraybackslash}X r r}
\toprule
Shape / representation & Status & Runtime (s) & Peak RSS (MiB) \\
\midrule
Path-like; released child tables & Completed & 334.44 & 179.5 \\
Balanced; released child tables & Completed & 293.95 & 1,839.4 \\
Star-like; released child tables & Memory limit exceeded & -- & 8,149.2 \\
Star-like; compact score records & Completed & 351.00 & 6,477.44 \\
\bottomrule
\end{tabularx}
\end{table}

\begin{table}[t]
\centering
\caption{Instrumented clique-tree DP results at $n=500$.}
\label{tab:clique-tree-convex-dp-scale}
\par\smallskip{\footnotesize States counts created DP state keys; Calls count
max-plus convolution calls; Pair attempts count input-entry pairs examined.
Runtime is measured with counters enabled; memory is peak Python allocation
traced by \texttt{tracemalloc}.\par}
\small
\begin{tabular}{r l r r r r r}
\toprule
$\omega$ & Shape & States & Runtime (s) & Peak (MB) & Calls & Pair attempts \\
\midrule
3 & Path-like & 248,810 & 1.0428 & 64.37 & 10,934 & 376,560 \\
3 & Star-like & 4,465 & 0.8326 & 50.22 & 10,934 & 362,742 \\
3 & Balanced & 10,342 & 0.6712 & 50.25 & 10,934 & 152,918 \\
4 & Path-like & 332,005 & 1.2139 & 71.93 & 22,816 & 473,002 \\
4 & Star-like & 8,459 & 0.9411 & 50.03 & 22,816 & 395,816 \\
4 & Balanced & 15,865 & 0.6998 & 50.09 & 22,816 & 154,204 \\
5 & Path-like & 402,608 & 1.4385 & 80.24 & 46,530 & 557,402 \\
5 & Star-like & 16,401 & 1.1436 & 52.71 & 46,530 & 433,058 \\
5 & Balanced & 30,879 & 0.8633 & 50.21 & 46,530 & 152,420 \\
6 & Path-like & 448,911 & 1.6728 & 86.16 & 93,860 & 617,613 \\
6 & Star-like & 32,179 & 1.4850 & 58.44 & 93,860 & 434,564 \\
6 & Balanced & 53,016 & 1.1131 & 50.11 & 93,860 & 198,778 \\
\bottomrule
\end{tabular}
\end{table}

\begin{table}[t]
\centering
\caption{High-$\beta$ scalability results. Each entry is the arithmetic
mean over path-like, star-like, and balanced clique trees.}
\label{tab:high-beta-scaling}
\small
\begin{tabular}{r r r r r r}
\toprule
$n$ & $\beta$ & Mean states & Mean time (s) & Mean RSS (MiB) & Python peak (MiB) \\
\midrule
200 & 6  & 39,459     & 0.38   & 56.3    & 9.6 \\
200 & 8  & 95,115     & 1.06   & 66.7    & 15.1 \\
200 & 10 & 300,293    & 3.68   & 152.4   & 51.0 \\
200 & 12 & 1,093,178  & 13.79  & 416.5   & 156.5 \\
200 & 14 & 4,248,757  & 54.14  & 1,480.4 & 601.1 \\
300 & 8  & 162,801    & 1.78   & 89.4    & 26.2 \\
300 & 10 & 461,211    & 5.70   & 207.0   & 75.2 \\
300 & 12 & 1,689,041  & 21.38  & 617.6   & 253.0 \\
300 & 14 & 6,447,774  & 83.07  & 2,181.3 & 926.5 \\
500 & 8  & 339,706    & 3.45   & 209.0   & 82.7 \\
500 & 10 & 898,343    & 10.42  & 355.2   & 136.0 \\
500 & 12 & 2,965,980  & 37.44  & 1,084.7 & 454.3 \\
500 & 14 & 11,033,092 & 144.88 & 3,818.0 & 1,633.7 \\
\bottomrule
\end{tabular}
\end{table}

\begin{table}[t]
\centering
\caption{General CDM contraction tests with exhaustive subset verification. CDM returns the scalar optimum, whereas the DP computes the full profile. The CDM/DP column reports $t_{\mathrm{CDM}}/t_{\mathrm{DP}}$ and is not a like-for-like runtime comparison.}
\label{tab:cdm-contraction-tests}
\small
\begin{tabular}{r r r r r r r}
\toprule
$n$ & $m$ & Optimum & Feasible sets & Contractions & Picard calls & CDM/DP \\
\midrule
8  & 14 & 5  & 89     & 5  & 13 & $24.48\times$ \\
10 & 22 & 7  & 249    & 5  & 13 & $16.67\times$ \\
12 & 30 & 7  & 577    & 21 & 37 & $44.19\times$ \\
14 & 38 & 8  & 1,401  & 29 & 53 & $42.36\times$ \\
16 & 46 & 10 & 3,841  & 37 & 69 & $24.66\times$ \\
18 & 54 & 11 & 11,929 & 45 & 85 & $62.48\times$ \\
\bottomrule
\end{tabular}
\end{table}

\section{Treewidth limitations of the CDM rooted-poset representation}
\label{app:cdm-hasse-treewidth}

The no-blocking-arcs condition in the CDM framework does not impose a
structural bound on the treewidth of the associated rooted-poset Hasse
graph. In fact, the corresponding class is minor-universal, even when
the rooted posets have height three. We give an explicit construction,
which also determines the Hasse-graph treewidth exactly.

We first give a parameterized family for which the Hasse graph and
its treewidth can be determined exactly. Let $S,R,X_1,\ldots,X_m$
be pairwise disjoint sets with
\[
 |S|=s,\qquad |R|=|X_i|=r,
\]
where $s,m,r$ are positive integers. Define a chordal graph
$G_{s,m,r}$ whose maximal cliques are
\[
 K_0=S\cup R,\qquad K_i=S\cup X_i\quad(1\le i\le m).
\]
A clique tree is the star centred at $K_0$, and every edge of this
clique tree has separator $S$. Apply the full CDM extension: add a
dummy vertex $d_i$ adjacent to every vertex of $K_i$, for
$0\le i\le m$. The minimal separator of the extended graph is
exactly $S$. Consequently, its separator-inclusion digraph has no
arcs, so the root $K_0$ has no blocking arcs.

Root the associated CDM poset at $d_0$. Put
\[
 L_i=X_i\cup\{d_i\}\quad(1\le i\le m).
\]
The chordless-path definition of the rooted relation gives precisely
\[
 d_0\prec z\quad(z\in S\cup R\cup L_1\cup\cdots\cup L_m),
 \qquad
 s_0\prec z\quad(s_0\in S,\ z\in L_1\cup\cdots\cup L_m),
\]
with no other strict relations. Thus the cover relations are the
edges from $d_0$ to $S\cup R$ and all edges between $S$ and
$L_1\cup\cdots\cup L_m$. In particular, the Hasse graph is the
complete bipartite graph with parts $S$ and
$\{d_0\}\cup L_1\cup\cdots\cup L_m$, together with the $r$
pendant vertices in $R$ adjacent to $d_0$.

\begin{proposition}[Exact treewidth of a parameterized CDM family]
\label{prop:cdm-hasse-exact-family}
For all positive integers $s,m,r$, the rooted poset defined by this
construction satisfies
\[
 \operatorname{tw}(H(P_{K_0}))
 =\min\{s,\,1+m(r+1)\}.
\]
\end{proposition}

\begin{proof}
The non-pendant part of the Hasse graph is
$K_{s,\,1+m(r+1)}$. The treewidth of $K_{a,b}$ is
$\min\{a,b\}$, and adding pendant vertices does not change
treewidth. The formula follows.
\end{proof}

Taking $m=2$ and $r=s$ gives a chordal graph with three maximal cliques for which
$\operatorname{tw}(H(P_{K_0}))=s$. Hence the treewidth is unbounded
even within this particularly restricted family of clique trees.

The first construction already shows unbounded treewidth. We now
strengthen this conclusion to minor-universality and derive an exact
treewidth formula for every input graph.

Let $F=(V,E)$ be a finite simple graph with at least one edge. Add
isolated vertices if necessary so that $|V|\ge 3$. This does not change
$\operatorname{tw}(F)$. Construct a chordal graph $G_F$ by making $V$ a
clique $K_0$ and, for each edge $e=\{u,v\}\in E$, adding a private
vertex $x_e$ adjacent precisely to $u$ and $v$. The maximal cliques
are $K_0=V$ and $K_e=\{u,v,x_e\}$ for $e=\{u,v\}\in E$. A clique tree
is the star with centre $K_0$ and leaves $K_e$, whose separators are
$S_e=\{u,v\}$.

Form the full CDM extension by adding a dummy vertex $d_0$ adjacent to
every vertex of $K_0$ and a private dummy vertex $d_e$ adjacent to every
vertex of $K_e$, for each $e\in E$. The maximal cliques of the extended
graph are $K_0\cup\{d_0\}$ and $K_e\cup\{d_e\}$. Its minimal
separators are exactly the sets $S_e$. Since $F$ is simple, these are
distinct two-element sets, so no one properly contains another. Hence
the separator-inclusion digraph has no arcs, and in particular there
are no $K_0$-blocking arcs.

Root the CDM poset at $d_0$. By the chordless-path definition of the
rooted relation, the strict predecessors of a vertex $w\in V$ consist
only of $d_0$. For $e=\{u,v\}$, the chordless paths from either $x_e$
or $d_e$ to $d_0$ are exactly the two paths through $u$ and $v$,
respectively. Thus the strict relations are generated by
\[
 d_0\prec w\quad(w\in V),\qquad
 u,v\prec x_e,d_e\quad(e=\{u,v\}\in E),
\]
where the latter notation means that both $u$ and $v$ precede each of
$x_e$ and $d_e$; transitivity also gives $d_0\prec x_e,d_e$. The cover
relations are therefore precisely
\[
 d_0w\quad(w\in V),\qquad
 ux_e,vx_e,ud_e,vd_e\quad(e=\{u,v\}\in E).
\]
In particular, the rooted poset has height exactly three, where height
is the maximum number of elements in a chain.

\begin{theorem}[Minor-universality and exact treewidth]
\label{thm:cdm-hasse-minor-universal}
For every finite simple graph $F$ with at least one edge, there is a
chordal graph and a root clique satisfying the CDM no-blocking-arcs
condition whose rooted poset $P$ has height three and whose Hasse graph
$H(P)$ satisfies
\[
 F\preceq_{\mathrm{minor}} H(P),\qquad
 \operatorname{tw}(H(P))=\operatorname{tw}(F)+1.
\]
Consequently, the class of Hasse graphs arising from CDM rooted posets
with no blocking arcs is minor-universal and has unbounded treewidth.
\end{theorem}

\begin{proof}
For each edge $e=\{u,v\}$, the Hasse graph contains the path
$u-x_e-v$. Deleting the vertices $d_e$ and contracting one edge of
each such path produces the cone $F^+$ obtained from $F$ by adding a
universal vertex $d_0$. Thus $F$ is a minor of $H(P)$ and
\[
 \operatorname{tw}(H(P))\ge
 \operatorname{tw}(F^+)=\operatorname{tw}(F)+1.
\]
For the reverse inequality, take a tree decomposition of $F$ of width
$k=\operatorname{tw}(F)$ and add $d_0$ to every bag. For each edge
$e=\{u,v\}$, choose a bag containing $u$ and $v$ and attach to it the
two bags $\{u,v,x_e\}$ and $\{u,v,d_e\}$. The resulting tree
decomposition covers every Hasse edge and satisfies the running-intersection
condition. Its width is at most $\max\{k+1,2\}=k+1$, since $F$ has
at least one edge and hence $k\ge 1$. This proves the equality.
\end{proof}

The theorem rules out a bounded-treewidth explanation based solely
on the no-blocking-arcs condition, even for rooted posets of fixed
height. This is a limitation of treewidth-based analysis, not a hardness
result for maximum-weight closure or the optimization problems studied
here.

\section{Compact score records for child indexing}
\label{app:compact-score-records}

For each separator trace $X_i$, the child index stores two score profiles,
one for each activity value. A profile is represented by a triple
$(q_0,v_0,D)$, where $(q_0,v_0)$ is stored inline and $D$ is an overflow
dictionary for any additional count coordinates. The empty profile is
$(\bot,\bot,\bot)$. Inserting a pair $(q,v)$ updates the profile according to the following
cases:
\begin{enumerate}
\item If the profile is empty, set $(q_0,v_0,D)=(q,v,\bot)$.
\item If $q=q_0$, replace $v_0$ by $\max\{v_0,v\}$.
\item If $q\ne q_0$ and $D=\bot$, allocate $D=\{q\mapsto v\}$.
\item Otherwise, set $D[q]\leftarrow\max\{D[q],v\}$, inserting $q$ if
      it is not already present.
\end{enumerate}
Iteration over a profile returns the inline pair, if present, followed
by all entries of $D$. Its size is zero for the empty profile and
$1+|D|$ otherwise. Thus the representation is exactly equivalent to a
count-to-value dictionary: it changes only where the first entry is
stored, and it preserves every finite count coordinate and its maximum
value. In particular, no count coordinate is discarded or approximated.
The two activity profiles are updated independently for each separator
trace. The implementation uses this representation when constructing
the child index described in Section~\ref{subsec:boundary-complexity}.

\section{Proof of the split-graph hardness results}
\label{app:split-hardness}

\begin{proof}[Proof of Theorem~\ref{thm:split-graph-np-hardness}]
Membership in NP follows from the component-neighborhood
characterization in Proposition~\ref{thm:monophonic-component-neighborhood}.
A proposed set can be checked for its cardinality, weight, and
monophonic convexity in polynomial time.

We reduce from Clique~\cite{Karp1972}. Since the target
size satisfies $k\ge2$, deleting isolated vertices preserves the
existence of a $k$-clique. We may therefore assume that the input graph
$G=(V,E)$ has no isolated vertices. Let $n=|V|$, $m=|E|$, and
$c=\binom{k}{2}$. Construct a split graph $H$ whose clique is
\[
K=V\cup\{r\},
\]
and whose independent set contains one vertex $z_e$ for each
$e=uv\in E$, adjacent precisely to $u$ and $v$. Set
\[
w(r)=m+1,\qquad w(z_e)=1\ (e\in E),\qquad
w(v)=0\ (v\in V),
\]
and let
\[
q=1+k+c,\qquad B=m+1+c.
\]
The construction has polynomial size, and all weights are nonnegative
integers bounded by $m+1$.

For every set $R$ containing $r$, monophonic convexity is equivalent
to
\[
z_{uv}\in R\quad\Longrightarrow\quad u,v\in R
\qquad(uv\in E).
\tag{1}\label{eq:split-convexity-condition}
\]
Indeed, if $z_{uv}\in R$ but $u\notin R$, the component of $H-R$
containing $u$ has both $r$ and $z_{uv}$ in its neighborhood. These
vertices are nonadjacent, contradicting the component-neighborhood
characterization. Conversely, under (1), every component of $H-R$
has a clique neighborhood: a component meeting $K$ has all selected
neighbors in $K$, since (1) excludes a selected $z_e$ adjacent to an
unselected endpoint; a component disjoint from $K$ is a single vertex
$z_{uv}$ with neighborhood $\{u,v\}$.

If $G$ has a clique $X$ of size $k$, then
\[
R=\{r\}\cup X\cup\{z_e:e\in E(G[X])\}
\]
is monophonically convex and satisfies $|R|=q$ and $w(R)=B$.
Conversely, suppose that $H$ has a monophonically convex set $R$ with
$|R|=q$ and $w(R)\ge B$. Since a set omitting $r$ has weight at most
$m$, we have $r\in R$. Let $X=R\cap V$ and
$F=\{uv\in E:z_{uv}\in R\}$. By (1), $F\subseteq E(G[X])$, while
the cardinality and weight constraints give
\[
|X|+|F|=k+c,\qquad |F|\ge c.
\]
It follows that $|X|\le k$, and hence
\[
c\le |F|\le |E(G[X])|\le\binom{|X|}{2}
\le\binom{k}{2}=c.
\]
All inequalities are equalities, so $|X|=k$ and $X$ is a clique in
$G$. This proves the reduction.

Since $G$ has no isolated vertices, every vertex of $V(G)$ belongs
to at least one edge-clique $\{u,v,z_e\}$, as well as to the central
clique $K=V(G)\cup\{r\}$. Thus every vertex of $V(G)$ is
non-simplicial in $H$. In contrast, $r$ and every $z_e$ belong to
exactly one maximal clique and are simplicial. Hence the non-simplicial
core is $H[V(G)]$, a clique of size $|V(G)|$. Since
$V(G)\subseteq K$ and $K$ is a clique in $H$, we have
$\omega(H[V(G)])=|V(G)|$. Proposition~\ref{prop:beta-core}
therefore gives
\[
\beta(H)=|V(G)|.
\]

\end{proof}

\begin{proof}[Proof of the W{[}1{]}-hardness and ETH lower bound]
The reduction maps $k$ to
$q=1+k+\binom{k}{2}=\Theta(k^2)$ and produces a graph with
$N=n+m+1=O(n^2)$ vertices. The claims follow from the corresponding
parameterized lower bounds for Clique.

\end{proof}

\end{document}